\documentclass[letterpaper, preprint, paper,10pt]{AAS} % for preprint proceedings
\ifdefined\XeTeXrevision
  \usepackage[no-math]{fontspec}
\fi

\usepackage{bm}
\usepackage{amsmath}
\usepackage{subfigure}
\usepackage{array}
\usepackage{arydshln}                 % dashed rules in tables; load after array
\usepackage{multirow}
\usepackage{enumitem}                  % tight list spacing (below)
\setlist{topsep=0pt, partopsep=0pt, itemsep=1pt, parsep=0pt}
\usepackage{placeins}
\usepackage{pifont}                    % filled circled numbers, matching the evolution figures' markers
\usepackage[colorlinks=true, pdfstartview=FitV, linkcolor=black, citecolor=black, urlcolor=black]{hyperref}
\usepackage{overcite}
\usepackage{footnpag}                  % make footnote symbols restart on each page

\newif\ifshowedits
\showeditstrue       % <-- set to \showeditsfalse for clean version

\definecolor{editcolor}{rgb}{0.85,0.42,0.0}  % orange, for text still to be written or checked
\ifshowedits

\else

\fi
\newcommand{\mk}[1]{\unskip~\ding{\numexpr181+#1\relax}}  % marker n of an evolution figure, never alone on a line

\PaperNumber{27-589}

\begin{document}

\title{Automated Space Mission Design via Agentic Loops}

\author{Yuji Takubo \thanks{Ph.D. Candidate, Dept. of Aeronautics and Astronautics, Stanford University, Stanford, CA 94305},
Simone D'Amico \thanks{Associate Professor, Dept. of Aeronautics and Astronautics, Stanford University, Stanford, CA 94305. AAS Fellow, AIAA Fellow}}

\maketitle{}

\begin{abstract}
Space mission design proceeds through repeated cycles in which a nominal trajectory is generated in a tractable planning model and then verified by an independent simulation, such as statistical navigation analysis or evaluation of scientific returns.
When verification reveals a failure, engineers must decide where it comes from and what to revise, spanning from the adopted dynamics model to algorithms and associated parameters.
This paper presents a framework in which a large language model (LLM)-based coding agent proposes these revisions, orchestrates the existing design tools, and revises the planner or writes its own analysis code when they fall short, while an independent verification module evaluates every nominal trajectory candidate against unchanged acceptance criteria.
The framework is demonstrated on three challenging problems: an elliptic-orbit rendezvous, an Earth--Moon low-energy transfer, and a segment of Europa Clipper's multi-flyby moon tour.
For all three cases, the proposed framework reproducibly reaches a trajectory that satisfies the mission requirements without the intervention of human decision-making.
By turning labor-intensive mission design revision into a closed-loop agentic workflow, this framework opens a path toward space mission design at scale.
\end{abstract}

\section{Introduction}

Spacecraft trajectory design is rarely a one-pass optimization problem. Whether the mission involves a rendezvous, ascent vehicle, or interplanetary transfers, the design process follows the same pattern despite very different dynamics. 
This process begins with the generation of a nominal trajectory using tractable dynamics and guidance models, followed by navigation, dispersion, and operational analyses that evaluate its performance under an associated trajectory correction maneuver (TCM) policy. 
Deficiencies identified through these analyses guide the next design revision. 
This iteration is necessary because nominal trajectory design cannot include every relevant uncertainty, modeling discrepancy, or mission requirement. 
Quantifying the consequences, such as collision probability, terminal-state dispersion, statistical $\Delta v$, or capture probability, usually requires dedicated statistical analyses that are too expensive to embed in optimization. 
The iteration also requires engineering judgment, where analysts must interpret the large volumes of Monte Carlo results and respective failures, select a design variable to change, and anticipate the effect on competing requirements \cite{patel2021porter}.
Therefore, this iterative process depends heavily on domain-specific knowledge and human expertise, which limit how fast and how widely mission design can scale.

Two broad approaches have been pursued in the literature to reduce this burden. 
The first approach formulates more downstream requirements directly within the trajectory optimization problem.
This includes developments in the treatment of uncertainties (e.g., chance-constraints \cite{blackmore2011chance}, linear covariance analysis \cite{jin2020robust}, co-design of nominal and feedback control policy \cite{ridderhof2019nonlinear}), discrete and conditional requirements \cite{szmuk2020successive}, and mid-fidelity dynamics models that bridge a low-fidelity model and a high-fidelity ephemeris model (HFEM) \cite{park2025bridging}.
These methods have steadily increased the quality of trajectory generation, although each extension targets a particular class of requirement, and embedding the full navigation and operational verification chain in trajectory optimization can be computationally prohibitive.
In contrast, the second approach treats downstream analyses as black-box evaluators and explores candidate nominal trajectory designs through derivative-free global search \cite{vasile2010global}. 
Such search has been coupled directly to statistical navigation analysis, for example to minimize the 99th-percentile $\Delta v$ (i.e., $\Delta v_{99}$) \cite{arya2024stochastic} or to trade robustness against control cost under uncertainty \cite{li2010optimal}. 
These methods accommodate arbitrary evaluators, but population-based search can require many expensive evaluations. 
Additionally, they do not explicitly identify a physical mechanism underlying a failed requirement and select a revision accordingly. 

Recent advances in large language model (LLM)-based agents offer a complementary approach to automating such iterative decision-making processes. 
LLMs and multi-modal foundation models can be integrated into other neural networks to generate sequential decisions from a shared latent space \cite{intelligence2025pi_, takubo2026language}. 
In contrast, by integrating LLMs with external tools, agentic frameworks have demonstrated the ability to select actions, interpret feedback, and revise subsequent decisions across complex tasks \cite{yao2023react}. 
This approach has been applied to simulation-driven aerospace guidance and control designs \cite{xiao2026gsmultiagent, jain2026autoresearch, del2026can}, and, in robotics, to agents that write reward functions and edit training algorithms to improve a policy on hardware, known as \textit{self-improvement} \cite{xiao2026enpire}. 
These developments motivate a separation between high-level decision-making and numerical computation, in which LLMs propose candidate actions or designs while domain-specific tools provide physics-based simulation and verification \cite{takubo2026orbittamp, brosius2026pluto}. 
This separation is particularly relevant to space mission design and analysis, where practitioners already hold validated planning, targeting, and navigation-analysis tools, and the bottleneck is deciding how to adjust them when verification fails. 

This paper proposes an automated mission design framework that allows a pretrained coding agent to revise the trajectory generation module until the design passes the independent verification that checks the mission requirements.
At each iteration, the agent interprets the current design and verification results, proposes a physical explanation for a failed requirement, selects a revision, and predicts the direction of change in a metric. 
An independent verification module then evaluates the trajectory, which determines acceptance from the predefined requirements, and the observed outcome informs the next proposal. 
The agent may also revise the underlying dynamics model or trajectory optimization algorithm as the design progresses.
This paper demonstrates the effectiveness of this method through three case studies across three dynamical systems of increasing complexity: an elliptic-orbit rendezvous, an Earth--Moon low-energy transfer, and a Europa Clipper moon tour segment.
The contributions of this paper are threefold:
\begin{itemize}
    \item An integrated LLM-agentic framework that automates the design-revision procedure in space mission design, which links each proposed change to numerical evidence, a hypothesized failure mechanism, and a predicted change in performance. 
    \item A common interface that allows the same revision loop to operate across missions with different planning models, nominal guidance methods, navigation systems, truth dynamics, and verification analyses.
    \item A comparative evaluation on three representative mission classes, assessing the effects of editable design layers and revision policies under a fixed verification budget, with submitted designs checked on independent Monte Carlo samples or by deterministic re-evaluation.
\end{itemize}

\section{Methodology}

\begin{figure}[ht!]
    \centering
    \includegraphics[width=0.8\linewidth]{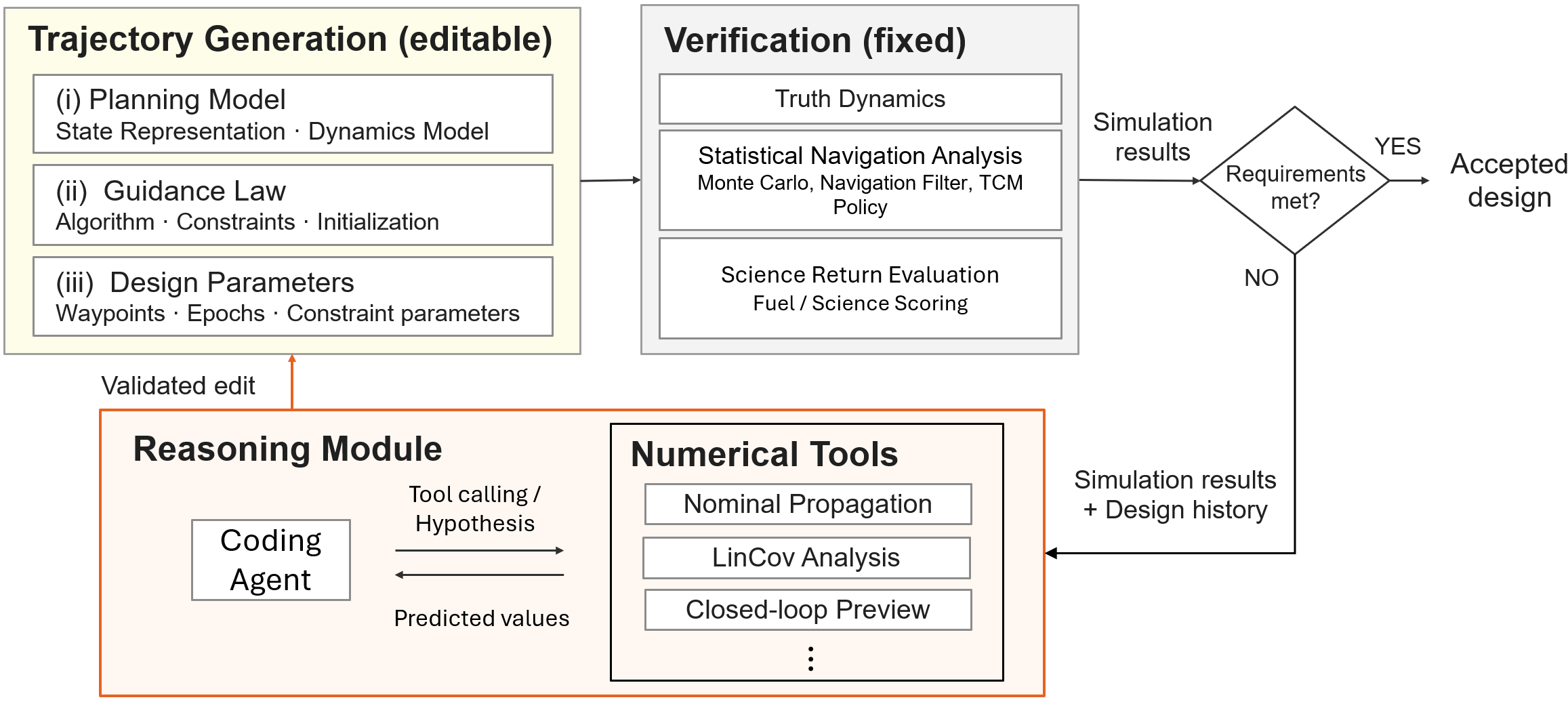}
    \caption{Iterative mission design with agent-proposed revisions and an independent verification module.}
    \label{fig:llm_loop}
\end{figure}

Figure~\ref{fig:llm_loop} illustrates the proposed agentic mission design framework based on the iteration over three main components: the editable trajectory generation module, the independent verification module, and the reasoning module with its numerical tools.
Each iteration comprises the (1) trajectory generation, (2) independent verification, and (3) agentic reasoning and revision, where the agent also decides when to submit and which accepted candidate to submit. 
It may continue after the first acceptance to increase margin or test a hypothesis. 
The session ends when the agent submits a candidate, exhausts its budget, or finds no viable next step.

\subsection{Trajectory Generation}

First, the trajectory generation module produces an open-loop nominal control profile through a three-layer hierarchy that mirrors standard mission-design abstraction: (i) the planning dynamics model, which sets the physical fidelity, (ii) the guidance law, which establishes the underlying control structure, and (iii) the design parameters supplied to that law, which define the tunable optimization space.
The guidance algorithm solves the problem defined by the design parameters in the dynamics of the planning model, so an edit to any one of them changes the nominal trajectory even when the other two are held fixed.
A failed requirement may therefore trace not only to a choice of design parameters but also to an approximation in the planning model or a limitation of the guidance law, so revisions are admitted at all three layers of the codebase.

Edits to layers (i) and (ii) may generate or modify the codebase.
Edits to layer (iii), such as shifting or retiming a waypoint, changing the arrival time where the scenario permits, or adding or removing a waypoint, must satisfy prescribed component-wise bounds and temporal constraints.
Before the independent verification, the framework rejects any candidate whose design parameters violate the predefined bounds of layer (iii), and compares code edits to layers (i) and (ii) against the original codebase, so that any change to a protected component is detected.
Rejected candidates are returned to the agent without verification.

\subsection{Independent Verification}

The trajectory generation module supplies a candidate of the nominal trajectory and maneuver sequence to the verification module, which evaluates the candidate against multiple mission requirements.
Across many missions, this verification is computationally expensive, which is a key bottleneck in the overall iterative mission design process. 
The module is independent of the agent and of trajectory generation, where its code, data, and acceptance criteria are fixed and protected from the agent's edits.
A candidate is accepted only when every mission requirement is satisfied.

Depending on the mission scenario, this paper uses two separate instantiations of the verification module: a statistical navigation analysis (used in the rendezvous and Earth–Moon transfer cases) and a deterministic science return evaluation (used in the Europa Clipper case).
In the statistical navigation analysis, the verification module performs a high-fidelity, closed-loop Monte Carlo simulation using a fixed seed across $N_{\mathrm{MC}}$ realizations, with a frozen navigation filter and a TCM policy controlling each simulated flight.
In each realization, an independent truth model propagates the executed motion and generates noisy measurements, the frozen navigation filter updates the state estimate, and the fixed TCM policy computes corrective maneuvers from that estimate.
The TCM policy's targeting algorithm is fixed within verification, but it propagates the state estimate to the next aim point using the current planning dynamics model from layer~(i).
Consequently, improving the planning model in layer~(i) changes the predicted residuals and thus the resulting corrective maneuvers, even though the targeting law and truth dynamics remain unchanged.
The verification module computes empirical probabilities, percentiles, and operational constraint checks from these realizations and returns statistics over the samples.

By contrast, in the science return evaluation, verification is purely deterministic and does not run the Monte Carlo navigation analysis.
The verification module checks that the candidate is a converged trajectory in the HFEM and evaluates its nominal fuel expenditure and science requirements using an independent scoring model to which the trajectory generation module has no access, as scoring depends on the specifications of the scientific instruments and the remainder of the mission.

\subsection{Reasoning Module}

The verification module reports which requirement fails and at which segment of the trajectory, but not which layer to revise or in what direction. 
In the reasoning module, the agent uses these diagnostics to propose a cause and select a revision.

\subsubsection{Coding Agent}

The module comprises a pretrained LLM-based coding agent working on an isolated copy of the codebase.
The agent is provided with a written contract of the session, which specifies the editable planner components, requirements, and evaluation budget. 
For each revision, the agent receives the current codebase (trajectory generation module), requirement thresholds, and verification diagnostics, together with the history of previous revisions and their outcomes.
It identifies a violated requirement or an opportunity for improvement, proposes a physical explanation, and identifies the edits to one or more of the layers (i)--(iii) with the reasoning trace.
Following a validation in the next revision, the next evaluation compares the observed metric change with the predicted response.
The proposal, rationale, prediction, and numerical outcome are retained in the experiment log, including for failed attempts, to inform subsequent revisions.

\subsubsection{Numerical Tools}

The agent is provided with the default numerical tools, which are designed to assist its reasoning process by assessing the performance of the current trajectory before submitting to a verification process.
The agent can invoke them directly or compose them into its own analysis scripts to quantify the proposed revisions.
They support quantitative diagnosis and screening without accessing the verification truth model or its evaluation data. 
Details of the scenarios, including the agent's own access to the truth model, are elaborated in the following section.

\section{Case Study}

The framework is demonstrated on three mission design problems: rendezvous with a target spacecraft in an elliptic orbit, an Earth--Moon low-energy transfer from low Earth orbit (LEO) to an $L_2$ Halo orbit, and the redesign of a segment of Europa Clipper's multi-flyby moon tour.
Each case study is organized by the components of Fig.~\ref{fig:llm_loop}: trajectory generation (planning dynamics, initial seed generation where applicable, guidance law, and design parameters), fixed independent verification (navigation, trajectory correction, and mission requirements), and the reasoning module's numerical tools.
The following subsections describe the initial setup, where Table~\ref{tab:editable_layers} summarizes exactly which components of layers (i)–(iii) the coding agent may edit in each case and which remain fixed.
Throughout, $\overline{(\cdot)}$ denotes a nominal quantity computed from the trajectory generation, and $\widehat{(\cdot)}$ denotes a quantity computed from the navigation estimate.

\begin{table}[htbp]
\centering
\caption{Scopes of code-editable layers and fixed acceptance criteria for the three mission cases.}
\label{tab:editable_layers}
\footnotesize
\renewcommand{\arraystretch}{1.2}
\begin{tabular}{@{}>{\raggedright\arraybackslash}p{0.16\linewidth} >{\raggedright\arraybackslash}p{0.26\linewidth} >{\raggedright\arraybackslash}p{0.26\linewidth} >{\raggedright\arraybackslash}p{0.26\linewidth}@{}}
\hline
Component & Elliptic-orbit rendezvous & Earth--Moon low-energy transfer & Europa Clipper tour segment \\
\hline
(i) Planning model
& Modify or implement new relative-dynamics models (initially HCW, qnsROE, or EROE), including propagation and sensitivity calculations.
& Modify or implement new force model, its parameters, and its propagation and sensitivity calculations.
& Fixed: the force model may be read and run but not edited. \\
(ii) Guidance law and formulation
& Modify provided guidance solvers (two-impulse, SIP, convex, SCP) or implement a new formulation, objective, constraint set, or solver.
& Modify the provided multiple-shooting formulation or implement a new formulation, objective, constraint set, or solver.
& Modify the provided forward–backward solver or implement a new shooting/optimization script and seeding strategy.\\
(iii) Design parameters
& Revise waypoint states, epochs, and count within bounds; the arrival epoch remains fixed for this case.
& Select the transfer-library row; adjust TCM epochs and count within bounds.
& Submit each flyby's closest-approach epoch and periapsis state and each leg's DSM epoch as a converged point of the problem. \\
Local scripts (Reasoning Module)
& \multicolumn{3}{>{\centering\arraybackslash}p{\dimexpr 0.78\linewidth+4\tabcolsep\relax}@{}}{Write and run arbitrary scripts (e.g., custom optimizers, what-if simulations) using readable repo tools; cannot access or modify protected verification code, or withheld truth models and Monte Carlo samples. } \\
\hline
Acceptance criteria (fixed)
& Joint terminal success $\ge 0.80$ (500~m, 0.5~m/s); $\Delta v_{95}\le 8$~m/s; saturation $\le 10\%$; controlled and passive safety probabilities each $\ge 0.99$.
& Joint insertion success $\ge 0.99$ (5~km, 0.3~m/s); spacecraft $\Delta v_{99}\le 32$~m/s (TLI excluded); saturation $\le 1\%$; Earth altitude $\ge 150$~km and Moon altitude $\ge 100$~km for every sample.
& Converged segment; closure (altitudes within 1~km, E16 and E23 $v_\infty$ within 10~m/s); total $\Delta v\le 32$~m/s; the seven science requirements of Table~\ref{tab:euclip_science}. \\
\hline
\end{tabular}
\end{table}

\begin{table}[!t]
\centering
\caption{Numerical parameters of the rendezvous and Earth--Moon transfer cases.}
\label{tab:parameters}
\footnotesize
\renewcommand{\arraystretch}{1.15}
\begin{tabular}{@{}>{\raggedright\arraybackslash}p{0.15\linewidth} >{\raggedright\arraybackslash}p{0.39\linewidth} >{\raggedright\arraybackslash}p{0.39\linewidth}@{}}
\hline
Parameter & Elliptic-orbit rendezvous & Earth--Moon low-energy transfer \\
\hline
\multicolumn{3}{@{}l}{\textit{Boundary conditions and timeline}} \\
Reference orbit
& Chief mean elements at J2000 TDB: $a=10{,}819.32$~km, $e=0.3663$, $i=75^\circ$, $\Omega=50^\circ$, $\omega=20^\circ$, $M_0=0^\circ$
& Departure from a 200~km circular LEO ($r=6,578$~km) in any plane, with a tangential TLI by the launch vehicle \\
Initial state
& $a\delta\bm\alpha_0=[-20.12,-215.00,9.24,4.02,3.27,6.32]$~km
& On the LEO; position and plane free \\
Terminal state
& $a\delta\bm\alpha_f=[0,\,3,\,0,\,0,\,0,\,0]$~km at $t_f=14$~h
& $L_2$ southern Halo (period 14.83~days) at phase $\phi=0.79$, $t_f=$ 2028-01-02 00:00 TDB: $\bm r_f^*=[446{,}248.1,\,-150{,}512.3,\,-35{,}996.1]$~km, $\bm v_f^*=[388.43,\,891.68,\,468.63]$~m/s (J2000) \\
Keep-out zone
& Sphere of radius 1.5~km about the chief, cleared by the propagated trajectory and by a passive drift of 6~h from every post-burn state
& Earth and Moon, at altitudes of at least 150 and 100~km ($R_{\mathrm{M}}=1{,}737.4$~km) \\
Design bounds, layer (iii)
& At most 4 waypoints; epochs within $\pm1$~h and states within $\pm[5,\,20,\,3,\,3,\,3,\,3]$~km of the initial waypoints; legs $\ge15$~min
& Any of the 74 initial guess trajectories; 4--8 correction maneuvers (DSMs and TCMs); TCMs $\ge24$~h after TLI, before arrival, and from other maneuvers; TCMs within 6~h of a DSM merge into it \\
\hline
\multicolumn{3}{@{}l}{\textit{Initial planner, layers (i), (ii), and (iii)}} \\
Discretization
& Convex solver: $N=162$; SCP: passive-safety drift sampled 72 times per orbit; impulses below 1~mm/s removed
& Multiple-shooting with free epochs on 19 nodes; SCP; burns below 1~cm/s cancelled \\
Initial design
& Convex guidance; waypoints $a\delta\bm\alpha$ [km]:\newline
4~h: $[-3.71,-60.00,-1.37,3.76,-1.03,2.82]$\newline
8~h: $[-1.21,-15.00,-0.86,2.35,-0.68,1.88]$\newline
11~h: $[-0.58,-4.00,-0.51,1.41,-1.13,-0.41]$
& Library row 42: time of flight 96.2~days, TLI 3,195.3~m/s, two DSMs totalling 16.72~m/s, HOI 0.26~m/s; TCMs 1 and 5~days after TLI and 10 and 4~days before arrival \\
\hline
\multicolumn{3}{@{}l}{\textit{Truth model and spacecraft}} \\
Truth forces
& GGM05C (5$\times$5), atmospheric drag (Harris--Priester) , cannonball SRP with cylindrical Earth shadow, $P_\odot=4.56~\mu$N/m$^2$
& Point masses, Earth's GGM05C (3$\times$3), cannonball SRP with cylindrical Earth and Moon shadows, $P_\odot=4.56~\mu$N/m$^2$ at 1~AU \\
Spacecraft
& Chief: 1,000~kg, drag area 5~m$^2$, SRP area 8~m$^2$; deputy: 8,000~kg, drag area 100~m$^2$, SRP area 140~m$^2$; both $C_D=2.2$, $C_r=1.3$
& 600~kg, SRP area 6~m$^2$; truth $C_r=1.3$; data sheet $C_r=1.1\pm0.2$ \\
\hline
\multicolumn{3}{@{}l}{\textit{Uncertainty, navigation, and correction}} \\
Measurements
& Relative position every 120~s; $\sigma=(2,\,0.5,\,2)$~m in VNB
& Position from ground tracking (cf. Eq.~\eqref{eq:cl_measurement}), $\sigma_\rho=100$~m, $\sigma_\theta=1~\mu$rad; from 1~h after TLI, every 2~h for 2~days, daily in cruise, every 6~h over the last 10~days \\
Initial dispersion, $P_0$
& Diagonal in VNB: $\sigma=(3,\,1,\,3)$~m and $(3,\,1,\,3)$~mm/s
& Position 1~km per axis; velocity from the TLI execution error (below), about 0.96~m/s per axis \\
Filter, $\widehat P_0$ and $Q_{\mathrm{acc}}$
& $\widehat P_0$ diagonal in VNB: $\sigma=(2,\,0.5,\,2)$~m and $(2,\,0.5,\,2)$~mm/s; $Q_{\mathrm{acc}}=10^{-10}I_3$~m$^2$/s$^3$
& $\widehat P_0=P_0$; $Q_{\mathrm{acc}}=10^{-10}I_3$~m$^2$/s$^3$ \\
Execution error (Gates model)
& 0.2\% and 0.3~mrad proportional; 0.3~mm/s fixed in magnitude and in pointing
& Spacecraft: 1\% and 10~mrad proportional, 1~mm/s fixed in each; TLI: 0.03\% and 0.3~mrad proportional, no fixed terms \\
Maneuver limits
& Correction $\le5$~m/s, commanded maneuver $\le7$~m/s
& Correction $\le50$~m/s \\
\hline
\end{tabular}
\end{table}

\vspace{-0.25em}
\subsection{Case Study 1: Elliptic-Orbit Rendezvous}

The first case study considers a long-range rendezvous maneuver for a deputy spacecraft approaching a chief spacecraft on an eccentric orbit around the Earth.
Unlike in a near-circular orbit, the relative motion varies with the chief's true anomaly, which makes physical intuition harder to establish.
The expected mission requirements involve the statistical terminal dispersion, total fuel cost including the TCMs, and the passive safety requirements, all of which are evaluated in the verification based on the Monte Carlo simulations under the high-fidelity dynamics model. 

\subsubsection{State Representation and Dynamics for Planning (Layer (i), editable)}

The initial state, terminal state, and intermediate waypoint states are specified using the mean eccentric relative orbital elements (EROE) scaled by the chief semimajor axis \cite{takubo2026unified}, $a\delta\bm\alpha = a [\delta a,\,\delta\lambda,\,\delta e_x,\,\delta e_y,\,\delta i_x,\,\delta i_y]^\top$.
Cartesian relative states $\bm x=[\bm r^\top,\bm v^\top]^\top$ are expressed in the chief-centered velocity-normal-binormal (VNB) frame, and mean EROE and Cartesian states are converted nonlinearly through the Keplerian orbital elements, with a first-order $J_2$ mean--osculating transformation.
The initial planning model uses the EROE's state transition matrix (STM) with secular-$J_2$ effects and the impulsive control mapping~\cite{takubo2026unified}, from which the nominal Cartesian trajectory is reconstructed through the nonlinear conversions.
Hill--Clohessy--Wiltshire (HCW)~\cite{clohessy1960terminal} and quasi-nonsingular ROE (qnsROE)~\cite{koenig_2017_new} dynamics may also be selected, with the mission states and waypoint bounds kept in EROE.

\subsubsection{Guidance Law and Design Parameters (Layer (ii)-(iii), editable)}\label{sec:rdv_guidance}

The nominal trajectory is set by a sequence of waypoint epochs and targeted states between the prescribed initial and terminal conditions.
The waypoint states, epochs, and count form the bounded design parameters of layer (iii), while the guidance solver and its formulation belong to layer (ii).
As initial options for the guidance law, four solvers are provided; (1) two-impulse guidance that chains position-targeting legs through the waypoints and matches the terminal velocity with the final impulse; (2) minimum-fuel guidance that optimizes the impulse epochs by semi-infinite programming (SIP)~\cite{koenig2020fast}; (3) convex guidance that solves a minimum-fuel program on a fixed discretized time grid~\cite{takubo2026agile}; and (4) sequential convex programming (SCP) guidance that adds a chance-constrained passive-safety constraint using the navigation-filter covariance and a Gates execution-error model~\cite{takubo2026agile, gates1963simplified}.
The convex and SCP guidance share the following discrete-time optimal control problem:
\begin{subequations}\label{eq:rdv_scp}
\begin{align}
    \min_{\{\bm s_i,\,\Delta\bm v_i\}}\quad & \sum_{i=0}^{N}\|\Delta\bm v_i\|_2 \\
    \text{subject to}\quad & \bm s_{i+1}=\Phi(t_{i+1},t_i)\big(\bm s_i+B_i\Delta\bm v_i\big), \quad i=0,\dots,N-1, \\
    & \bm s_0=\bm s_0^*,\quad \bm s_{i_w}^+=\bm s_w^*,\quad \bm s_N^+=\bm s_f^*,\quad \|\Delta\bm v_i\|_2\le\Delta v_{\max}, \\
    & 1-\bm s_i^{+\top}M_{ij}\,\bm s_i^{+}+2z_p\big\|(\Sigma_i^{+})^{1/2}M_{ij}\,\bm s_i^{+}\big\|_2\le 0, \quad i<N,\ j=0,\dots,n_\tau, \label{eq:rdv_scp_ps}
\end{align}
\end{subequations}
where $\bm s_i$ and $\bm s_i^+=\bm s_i+B_i\Delta\bm v_i$ are the state $a\delta\bm\alpha$ at node $i$ before and after its maneuver, $\Phi(t_{j},t_i)$ is the STM, $B_i$ is its control input matrix, and $i_w$ is the node at waypoint $w$'s epoch.
In Eq.~\eqref{eq:rdv_scp_ps}, $M_{ij}=(\Psi_{ij}\Phi_{ij})^\top D\,(\Psi_{ij}\Phi_{ij})$, with $\Phi_{ij}=\Phi(t_i+\tau_j,t_i)$ and $\Psi_{ij}=\Psi(t_i+\tau_j)$, where $\Psi(t)$ linearly maps the optimization variables (e.g., EROE) to the Cartesian state ($\Psi_i=\Psi(t_i)$), and $D=\mathrm{blkdiag}(\mathrm{diag}(\bm\rho)^{-2},\,0_3)$ for the spherical keep-out zone (KOZ) of radii $\bm\rho=[1.5,\,1.5,\,1.5]$~km, so that $\bm s_i^{+\top}M_{ij}\bm s_i^+$ is the squared normalized distance from the chief after a drift of $\tau_j\in[0,T_{\mathrm{ps}}]$.
Its first-order standard deviation, $2\|(\Sigma_i^+)^{1/2}M_{ij}\bm s_i^+\|_2$, is scaled by the standard-normal quantile $z_p\approx2.33$ of $p=0.99$, where the post-burn covariance $\Sigma_i^+=\Psi_i^{-1}P_i^-\Psi_i^{-\top}+\sigma_G^2B_iB_i^\top$ adds an isotropic execution error, set by the larger fixed Gates term $\sigma_G$, to the filter's pre-burn covariance $P_i^-$. 

Without Eq.~\eqref{eq:rdv_scp_ps}, Eq.~\eqref{eq:rdv_scp} is the second-order cone program of convex guidance.
SCP guidance linearizes Eq.~\eqref{eq:rdv_scp_ps} at every drift sample about the current iterate and solves the convexified problem~\cite{oguri2023successive}, initialized from the convex solution, and then removes small impulses and reoptimizes with the remaining maneuver epochs fixed.
Note that the SCP's safety margin covers only the knowledge error $P_i^-$ and the fixed Gates terms and omits dispersion of the propagated state about the nominal trajectory as errors accumulate through closed-loop corrections.
The SCP formulation also predicts each drift with the planning model's STM rather than the nonlinear truth model.
A single SCP solve can therefore satisfy Eq.~\eqref{eq:rdv_scp_ps} and still fail the passive-safety requirement in the independent verification.
A revision proposed by the agent may address this shortfall in the guidance law (layer (ii)) or, because waypoints set the full-state aim points of the trajectory correction, in the design parameters (layer (iii)).

\subsubsection{Navigation (Verification, fixed)}

An extended Kalman filter (EKF) is adopted to perform the estimation of the Cartesian relative state with the chief state, in which perfect knowledge of chief state is assumed~\cite{alfriend2009spacecraft}.
The navigation's dynamics model includes two-body gravity and $J_2$ but omits drag and solar radiation pressure (SRP) with the process noise $Q_{\mathrm{acc}}$ representing the unmodeled acceleration.
The filter is initialized with $\widehat{\bm x}_0=\bm x_0+\bm e_0$, where $\bm e_0\sim\mathcal N(\bm 0,\widehat P_0)$ is independent of the initial physical state dispersion.
Relative-position measurements $\bm z_k=H\bm x_k+\bm\nu_k$, with $H=[I_3\;0_3]$ and $\bm\nu_k\sim\mathcal N(\bm 0,R)$, update the estimate on a fixed schedule, before any maneuver command at the same epoch.

\subsubsection{Trajectory Correction (Verification, fixed)}

At each control epoch $t_j$, the TCM policy computes a command $\Delta\bm v_j=\Delta\overline{\bm v}_j+\delta\bm v_j$ from the pre-burn navigation estimate.
The estimate is propagated in the planning coordinates to the next aim point with the remaining nominal maneuvers fixed, and only the current maneuver is corrected, by a least-squares fit to the full-state residual at the next waypoint's nominal state, or to the position residual at a position-only aim point.
At arrival, the command matches the prescribed terminal velocity, $\Delta\bm v_J=\bm v_f^*-\widehat{\bm v}_J^-$, where $J$ indexes the final maneuver and $\bm v_f^*$ is the Cartesian velocity of the terminal state.

\subsubsection{Verification and Mission Requirements (Verification, fixed)}

In the verification module, the chief and deputy are propagated separately under nonlinear truth dynamics model with a GGM05C gravity field to degree and order 5, Harris--Priester atmospheric drag, and SRP.
The initial Cartesian relative state is sampled as $\bm x_0\sim\mathcal N(\overline{\bm x}_0,P_0)$, and each candidate is evaluated on $N_{\text{MC}}=500$ samples.
Controlled safety requires the propagated trajectory to clear the KOZ, and passive safety requires the same of an uncontrolled drift from every post-burn state.
A candidate is accepted only if it meets all five requirements of Table~\ref{tab:editable_layers}: joint terminal accuracy, the 95th-percentile total $\Delta v$, maneuver saturation, controlled safety, and passive safety.
Joint terminal success requires both the position- and velocity-error norms to fall within the tolerances, and saturation is the fraction of samples in which any maneuver is limited.
The initial design fails three of these requirements: $\Delta v_{95}$ is 10.17~m/s, exceeding the 8~m/s limit, and both safety probabilities are zero because the nominal path itself passes 242~m from the chief, inside the KOZ.
The truth model, with its force models and parameters, is readable by the agent.
Note that the same failure occurs when the initial design is propagated in the navigation model, because the failure arises from the approximations of the initial planner.

\subsubsection{Numerical Tools (Reasoning Module)}

Besides the verification module, the agent has two design previews.
The nominal preview regenerates the nominal trajectory and reports its total and per-maneuver $\Delta v$, leg durations, targeting condition numbers, and safety margins.
The dispersion preview predicts the terminal errors and every requirement's statistic by linear covariance analysis ({LinCov}), with the variance contribution of each error source at each maneuver, using the planning model's STMs, nominal filter gains, and the linearized correction policy about a mean from a noise-free closed-loop flight in the navigation model.
The previews do not include the forces present only in the verification truth model.

\vspace{-0.25em}
\subsection{Case Study 2: Earth--Moon Low-Energy Transfer}

The second case study considers a ballistic low-energy transfer (LET)~\cite{parker2014lowenergy} from a 200~km circular LEO to an Earth--Moon $L_2$ southern Halo orbit.
After the launch vehicle's trans-lunar injection (TLI), the spacecraft coasts for about 100~days with a few deep-space maneuvers (DSMs) and trajectory correction maneuvers (TCMs), and arrives with a Halo orbit insertion (HOI).
The designer selects a seed from a library of initial guesses generated by a grid search in a lower-fidelity model and uses DSMs to match the prescribed boundary conditions.
Because the nonlinear dynamics are highly sensitive over the long flight, the designer also places TCMs to contain the dispersion.
The design parameters also include discrete choices: the initial seed chosen from a precomputed library, and its TCM schedule.

\subsubsection{State Representation and Dynamics for Planning (Layer (i), editable)}

The spacecraft state $\bm x=[\bm r^\top,\bm v^\top]^\top$ is the Earth-centered J2000 position and velocity.
The initial planning model treats the Earth, Moon, and Sun as point masses, with the Moon and Sun positions relative to the Earth from the DE440 ephemeris~\cite{park2021jpl}.
This model deliberately omits the Earth's $J_2$, which both the navigation and the truth model include, a known deficiency that a layer (i) revision can correct.

\subsubsection{Initial Seed Generation (fixed)}

The terminal state $(\bm r_f^*,\bm v_f^*)$ lies on an $L_2$ southern Halo orbit of the CR3BP at phase $\phi = 0.79$, mapped to J2000 at $t_f = \text{2028-01-02 TDB}$ through the pulsating rotating frame.
A library of 74 offline seeds is built by backward propagation of stable-manifold perturbations in the planning model~\cite{parker2006families}, retaining arcs whose first Earth perigee is prograde within $3{,}000$--$30{,}000~\text{km}$.

A chosen seed is corrected into a LEO-to-Halo transfer by multiple shooting with free node epochs:
\begin{subequations}\label{eq:cl_corrector}
\begin{align}
    \min_{\{t_i,\,\bm x_i,\,\Delta\bm v_i\}}\quad & \sum_{i=0}^{N}\|\Delta\bm v_i\|_2 \\
    \text{subject to}\quad & \bm x_{i+1}=\bm\varphi\big(t_{i+1};\,t_i,\ \bm x_i+\Gamma\Delta\bm v_i\big), \quad i=0,\dots,N-1, \\
    & \bm x_0\in\mathcal X_{\mathrm{LEO}},\quad \Delta\bm v_0\parallel\bm v_0, \qquad
      \bm r_N=\bm r_f^*,\quad t_N=t_f,\quad \Delta\bm v_N=\bm v_f^*-\bm v_N,
\end{align}
\end{subequations}
where $\bm x_i$ is the state at node $i$ before its maneuver, $\bm\varphi$ is the flow of the planning model, $\Gamma=[0_3\;I_3]^\top$, and $\mathcal X_{\mathrm{LEO}}$ is the set of states on a 200~km circular LEO in any plane.
At the HOI epoch, the impulsive burn is made to correct the terminal velocity mismatch.
Every seed uses the same 19-node grid with every epoch free except for the arrival node. 
The problem is solved with SCP~\cite{oguri2023successive}, whose sum-of-norms objective leads to sparse controls, and a final Newton iteration closes the defects with the node epochs fixed.
All 74 seeds converge, with times of flight of 95.7--116.0~days, TLIs of 3,193--3,198~m/s, zero to four DSMs, and a combined DSM and HOI cost of 0.13--21.5~m/s (median 15.8~m/s).

\subsubsection{Guidance Law and Design Parameters (Layer (ii)-(iii), editable)}

The design parameters in layer (iii) are the library row and the TCM schedule, with each TCM epoch given in days after TLI or before arrival, giving four to eight correction maneuvers, DSMs included, within the bounds of Table~\ref{tab:parameters}.
The guidance law in Eq.~\eqref{eq:cl_corrector} is initially given and is subject to modification by the agent, and a stored transfer is used as is while it remains feasible in the current planning model, and is otherwise re-corrected.
Before any evaluation, the framework checks that the nominal transfer departs tangentially from the LEO, places DSMs only at interior nodes, reaches $\bm r_f^*$ at $t_f$, and is no longer than the longest transfer in the initial seed library.

\subsubsection{Navigation (Verification, fixed)}

The closed-loop flight starts at TLI cutoff, with the initial true state dispersed by the LEO insertion error and the launch vehicle's TLI execution error.
The navigation filter is an EKF on $\bm x$ whose fixed dynamics add Earth's $J_2$ to the planning model.
It is initialized at the nominal state with covariance $P_0$.
Ground tracking provides position fixes $\bm z_k=\bm r_k+\bm\nu_k$, with
\begin{equation}
    \bm\nu_k\sim\mathcal N(\bm 0,R_k),\qquad
    R_k=\sigma_\rho^2\, \tilde{\bm r}_k\tilde{\bm r}_k^\top+\big(\sigma_\theta\|\bm r_k\|_2\big)^2\big(I_3-\tilde{\bm r}_k\tilde{\bm r}_k^\top\big),
    \label{eq:cl_measurement}
\end{equation}
where $\tilde{\bm r}_k=\bar{\bm r}_k/\|\bar{\bm r}_k\|_2$ approximates the line of sight from a ground station so that the cross-range noise grows from about 0.4~km at lunar distance to about 1.5~km at apogee.

\subsubsection{Trajectory Correction (Verification, fixed)}

Every correction maneuver retargets the nominal position at the next maneuver. Namely, the correction $\delta\bm v_j$ to the nominal maneuver $\Delta\overline{\bm v}_j$ at $t_j$ solves
\begin{equation}
    % TODO: better mathematical expressions? 
    \bm r\big(t_{j+1};\,t_j,\ \widehat{\bm x}_j^-+\Gamma(\Delta\overline{\bm v}_j+\delta\bm v_j)\big)=\overline{\bm r}_{j+1},
    \qquad \|\delta\bm v_j\|_2\le 50~\mathrm{m/s},
    \label{eq:cl_retarget}
\end{equation}
where $\overline{\bm r}_{j+1}$ is the nominal position at the next maneuver. 
This problem is solved via a Newton method using a single-shooting scheme, under the planning dynamics model.
A correction that exceeds the limit is scaled back to it and counted as saturated.
At arrival, the HOI matches the insertion velocity, $\Delta\bm v_{\mathrm{HOI}}=\bm v_f^*-\widehat{\bm v}_f^-$.

\subsubsection{Verification and Mission Requirements (Verification, fixed)}

The withheld truth model adds two forces to the navigation model: cannonball SRP with cylindrical Earth and Moon shadows, with $C_r=1.3$, and Earth's gravity field beyond $J_2$ to degree and order 3.
The truth model is withheld from the agent, although it sees the data sheet, which lists $C_r=1.1\pm0.2$, creating a slight mismatch between the truth model and the reported data-sheet value.
Each candidate is evaluated on $N_{\text{MC}} = 500$ samples and is accepted only if it meets the insertion accuracy, spacecraft $\Delta v_{99}$ (TLI excluded), saturation, and the altitude requirements (cf.~Table~\ref{tab:editable_layers}).
The initial design fails the first two, with a joint terminal probability of 0.26 and a $\Delta v_{99}$ of 89.1~m/s.

\subsubsection{Numerical Tools (Reasoning Module)}

Besides the fixed Monte Carlo evaluator, the agent has four previews of the current planner's nominal transfer.
The nominal preview reports the time of flight, the departure-epoch shift, the TLI, DSM, and HOI magnitudes, and whether the library transfer was re-corrected.
The LinCov preview propagates the linearized closed loop and reports maneuver-cost percentiles, terminal dispersion and success probability, saturation, and the variance contribution of each error source.
The unscented preview propagates sigma points of the injection and execution errors through the nonlinear closed loop with nominal filter gains, and reports its differences from LinCov.
The navigation-model preview runs a Monte Carlo simulation with a separate set of 200 samples, in which the navigation model propagates both the spacecraft and the filter while the current planning model targets the maneuvers.
LinCov and the unscented preview use the planning model for both control and estimation, so comparing them assesses the linear approximation, and comparing them with the navigation-model preview assesses the gap between the planning and navigation models.
None of them accesses the withheld truth model or verification samples.

\vspace{-0.25em}
\subsection{Case Study 3: Europa Clipper Jovian Moon Tour Segment}

The third case study redesigns a segment of Europa Clipper's multi-flyby tour 21F31\_V6~\cite{campagnola2025europa} \footnote{The trajectory data is available at \url{https://naif.jpl.nasa.gov/pub/naif/EUROPACLIPPER/kernels/spk/21F31_MEGA_L241010_A300411_LP01_V6_pad_scpse.bsp}.}, the eight Europa flybys E16 to E23.
This segment is called \textit{petal rotation}, in which repeated planar flybys of Europa, linked by 4:1$^{+}$ and 5:1$^{-}$ nonresonant transfers, rotate the ascending node of the spacecraft's orbit.
At the beginning, the agent starts from rough boundary conditions at E16 and E23 and a library of patched-conic initial guess trajectories, and must deliver a converged segment in HFEM that meets a fuel consumption and seven science requirements.

In tour design, a batch of flybys is redesigned between boundary conditions set by the rest of the tour, and the redesigned trajectory is accepted only after it is re-converged in an HFEM and its science return is evaluated over the whole tour~\cite{campagnola2025europa}.
In that process, a converged trajectory is screened for its probability of impact (PoI) under a perfect-knowledge assumption, and a light navigation analysis and the science evaluation follow once the entire tour has been continued.
This case study simplifies this process so that it omits the PoI screening and the navigation analysis, and it scores the science return as soon as the segment converges, with the rest of the tour held fixed rather than continued.
The case retains HFEM re-convergence and whole-tour science evaluation, neither of which is captured by the patched-conic seeds.

\begin{table}[tbp]
\centering
\caption{Numerical parameters of the Europa Clipper moon tour segment.}
\label{tab:euclip_parameters}
\footnotesize
\renewcommand{\arraystretch}{1.15}
\begin{tabular}{@{}>{\raggedright\arraybackslash}p{0.18\linewidth} >{\raggedright\arraybackslash}p{0.78\linewidth}@{}}
\hline
Parameter & Europa Clipper moon tour segment \\
\hline
\multicolumn{2}{@{}l}{\textit{Boundary conditions and timeline}} \\
Arrival at E16
& Incoming $\bm v_\infty$ within 10~m/s of $\bm v_{\infty,\mathrm a}^*=[-3{,}446.76,\,-2{,}163.88,\,-1{,}023.93]$~m/s (J2000, 4.20~km/s); epoch free \\
Handover at E23
& Outgoing $\bm v_\infty$ within 10~m/s of $\bm v_{\infty,\mathrm h}^*=[659.67,\,-3{,}623.47,\,-1{,}660.63]$~m/s (J2000, 4.04~km/s); every encounter epoch free \\
Altitude bands
& E16: 20--250~km; E17 to E23: 20--150~km; above the pck00011 Europa ellipsoid \\
Maneuvers
& One DSM per leg at a free epoch, from 4~d 1~h after closest approach until 3~d 1~h before the next; in flight, a post-flyby cleanup maneuver 3~d after and an approach maneuver 3~d before each flyby \\
\hline
\multicolumn{2}{@{}l}{\textit{Planning model}} \\
Force model
& Jupiter point mass and zonals $J_2$--$J_{10}$; Io, Europa, Ganymede, Callisto, the Sun, and Saturn as third bodies; Europa $J_2$ and $C_{22}$; cannonball SRP with Jupiter's shadow; ephemerides from the 21F31\_V6 \\
Spacecraft
& 3,900~kg, SRP area 110~m$^2$, $C_r=1.3$ \\
\hline
\multicolumn{2}{@{}l}{\textit{Verification}} \\
Convergence
& Continuity within 1~m and 0.1~mm/s at every node, where a burn node holds the state before its burn; altitudes within 1~km of their bands; $v_\infty$ constraints within 0.1~m/s \\
Science sampling
& Each flyby every 2~s within 40~min of closest approach; $0.2^\circ$ grid \\
Sensors
& Imager: nadir pushbroom, $48^\circ$ cross-track field of view, 218~$\mu$rad pixel, counted at 100~m/pixel or better (below 459~km) and solar incidence $\le80^\circ$. Radar sounder: nadir track below 1,000~km, any lighting. Radio link: Earth not blocked by Europa or Jupiter \\
\hline
\end{tabular}
\end{table}

\subsubsection{State Representation and Dynamics for Planning (Layer (i), fixed)}

The spacecraft state $\bm x=[\bm r^\top,\bm v^\top]^\top$ is the position and velocity relative to Jupiter in J2000.
The planning model uses HFEM (cf.~Table~\ref{tab:euclip_parameters}), and flyby altitudes are measured above Europa's triaxial reference ellipsoid, on which the closest approaches of the reference tour's reproduce the tabulated altitudes~\cite{campagnola2025europa} to 1~m.
Unlike in the first two cases, this dynamics model carries no deficiency because the independent verification considers only the nominal tour's science requirements.
Instead, the gap the design must bridge lies between the patched-conic seeds and the HFEM.

\subsubsection{Initial Seed Generation (fixed)}

The seeds are generated offline by Star~\cite{landau2022star}, a broad search algorithm that chains patched-conics Lambert arcs with optional impulsive maneuvers.
E16 is held at its reference epoch and E23 within two days of its own, where the six interior epochs are bounded only by times of flight that admit near-4:1 or 5:1 resonance legs, and the arrival at E23 must reach the nominal outgoing $\bm v_\infty$ with at most 150~m/s of powered-flyby $\Delta v$.
The 21 returned trajectories cost 127 to 200~m/s in DSMs and powered-flyby patches, where 11 solutions follow the reference tour's alternation of legs in its orbital resonance.
Each trajectory retains the encounter epochs, each leg's departure and arrival $\bm v_\infty$ in J2000, its DSM magnitude, and each flyby's patch $\Delta v$.
Although a row conveys the maneuver and flyby sequence and timing, its seed arcs, when propagated in the planning dynamics model (HFEM), exhibit position and velocity discontinuities.

\subsubsection{Guidance Law and Design Parameters (Layer (ii)-(iii), editable)}

The agent is provided with a pre-existing forward-backward multiple-shooting method, solved using SCP, that converges a patched-conic seed.
The method takes as decision variables each flyby's closest-approach epoch $\tau_k$ and Europa-relative periapsis state $\bm y_k=[\bm\rho_k^\top,\bm\nu_k^\top]^\top$, $k=1,\dots,n$, and the epoch $t_k^{\mathrm D}$ of one DSM per leg \footnote{The reference tour \cite{campagnola2025europa} includes up to few m/s of impulsive clean-up maneuver after 3-4 days of flybys, allowing two burns per leg.}:
\begin{subequations}\label{eq:eu_fb}
\begin{align}
    \min_{\{\tau_k,\,\bm y_k,\,t_k^{\mathrm D}\}}\quad & \sum_{k=1}^{n-1}\big\|\bm v_k^{\leftarrow}-\bm v_k^{\rightarrow}\big\|_2 \\
    \text{subject to}\quad & \bm r_k^{\rightarrow}=\bm r_k^{\leftarrow},\quad \tau_k+4~\mathrm{d}+1~\mathrm{h}\le t_k^{\mathrm D}\le\tau_{k+1}-3~\mathrm{d}-1~\mathrm{h}, \quad k=1,\dots,n-1, \\
    & \bm\rho_k^\top\bm\nu_k=0,\quad h_k^{\min}\le h(\bm\rho_k)\le h_k^{\max}, \quad k=1,\dots,n, \\
    & \big\|\bm v_{\infty,1}^{-}-\bm v_{\infty,\mathrm a}^*\big\|_2\le 10~\mathrm{m/s},\qquad
      \big\|\bm v_{\infty,n}^{+}-\bm v_{\infty,\mathrm h}^*\big\|_2\le 10~\mathrm{m/s} ,
\end{align}
\end{subequations}
where $[\bm r_k^{\rightarrow\top},\bm v_k^{\rightarrow\top}]^\top=\bm\varphi\big(t_k^{\mathrm D};\,\tau_k,\ \bm x_{\mathrm E}(\tau_k)+\bm y_k\big)$ 
and $[\bm r_k^{\leftarrow\top},\bm v_k^{\leftarrow\top}]^\top=\bm\varphi\big(t_k^{\mathrm D};\,\tau_{k+1},\ \bm x_{\mathrm E}(\tau_{k+1})+\bm y_{k+1}\big)$ are the arcs propagated forward from flyby $k$ and backward from flyby $k+1$ to the DSM epoch $t_k^{\mathrm D}$ of leg $k$.
Here $\bm\varphi$ is the flow of the planning model, $\bm x_{\mathrm E}$ is Europa's state, $h$ is the ellipsoid altitude, and $\bm v_{\infty,1}^{-}$ and $\bm v_{\infty,n}^{+}$ are the incoming asymptote of the first flyby and the outgoing asymptote of the last, with the nominal values $\bm v_{\infty,\mathrm a}^*$ and $\bm v_{\infty,\mathrm h}^*$.
Because no arc crosses a flyby, each flyby is a variable rather than the outcome of a long and highly sensitive propagation.
These epochs and periapsis states, with the DSM epochs, form the design parameters of layer (iii), and each DSM is the velocity jump that the point carries at its epoch.
Each altitude is held in its band or at a requested target, and a requested altitude is reached by continuation in steps of at most 10~km, with a short re-optimization at each step and a full one at the last.

\subsubsection{Verification and Mission / Science Requirements (Verification, fixed)}

Verification proceeds deterministically in two stages: (1)~trajectory feasibility, closure, and fuel checks, followed by (2)~whole-tour science evaluation.
In the first stage, because the agent may modify the solver in layer~(ii), the verification module first checks the submitted segment directly against the unmodified constraints of Eq.~\eqref{eq:eu_fb} within the tolerances of Table~\ref{tab:euclip_parameters} (node continuity, periapsis conditions, altitude bands, and boundary $v_\infty$ constraints).
The trajectory is then forwardly re-propagated without navigation or execution errors in the HFEM using the tour's correction cycle~\cite{boone2026europa}, where the clean-up and approach maneuvers are applied at the fixed epoch (cf. Table~\ref{tab:euclip_parameters}) to suppress numerical error growth across the flyby sequence.
Because the planner and verification module share the same force model, the re-propagated trajectory reproduces the submitted segment to within about 1~cm with total correction maneuvers of roughly $10^{-4}$~m/s.
Dynamical closure requires these corrections to remain below 0.01~m/s, every re-propagated flyby altitude to stay within 1~km of the submitted value, and the outgoing $v_\infty$ at E23 to remain within its 10~m/s bound.
The fuel requirement caps total $\Delta v$ at 32~m/s, rounding up the reference tour's 30.90~m/s cost over this segment \cite{campagnola2025europa}.
In the second stage, feasible candidates are scored on the re-propagated flybys against the seven whole-tour science requirements of Table~\ref{tab:euclip_science}.
A candidate is accepted only if it satisfies all feasibility, closure, fuel, and science requirements.

\begin{table}[tbp]
\centering
\caption{Science requirements of the Europa Clipper case, grouped by sensor and scored on the whole tour.}
\label{tab:euclip_science}
\footnotesize
\renewcommand{\arraystretch}{1.15}
\begin{tabular}{@{}l l >{\raggedright\arraybackslash}p{0.40\linewidth} l l@{}}
\hline
Sensor & ID & Measured quantity & Threshold & Reference tour (traj. segment share) \\
\hline
\multirow{2}{*}{Imager} & IMG-1 & Area imaged at 100~m/pixel or better, sunlit at incidence $\le80^\circ$ & $\ge8.889\times10^6$~km$^2$ & $8.98\times10^6$ ($0.89\times10^6$) \\
& IMG-2 & Area imaged at this resolution on two or more flybys & $\ge2.022\times10^6$~km$^2$ & $2.11\times10^6$ ($0.83\times10^6$) \\
\hline
\multirow{2}{*}{\begin{tabular}[c]{@{}l@{}}Radar\\sounder\end{tabular}} & RAD-1 & Sounding ground track below 1,000~km & $\ge134{,}000$~km & 136,371 (22,893) \\
& RAD-2 & Sounding-track crossings at $20^\circ$ or more & $\ge119$ & 121 (19) \\
\hline
\multirow{2}{*}{\begin{tabular}[c]{@{}l@{}}Radio\\link\end{tabular}} & GRV-1 & Earth in view within 10~min of closest approach on E17 to E22 below 100~km & every sample & every sample \\
& GRV-2 & $30^\circ$ bins of Europa's true anomaly sampled below 100~km with the Earth in view & $\ge11$ of 12 & 11 (1) \\
\hline
\begin{tabular}[t]{@{}l@{}}Tour\\design\end{tabular} & ALT-1 & Largest error of the E17 to E22 altitudes against the classes 25, 35, 50, 75, 75, and 100~km, in any order & $\le1$~km & 0.39~km \\
\hline
\end{tabular}
\end{table}

The science evaluation in this case study approximates the requirement checks that mission planners run on each candidate tour~\cite{campagnola2025europa}.
Specifically, it assumes three sensors with representative parameters (cf.~Table~\ref{tab:euclip_parameters}): (1) a nadir-pointed pushbroom imager that maps the sunlit surface, (2) a nadir-pointed radar sounder that profiles the ice shell beneath the ground track, and (3) a radio link to Earth that measures Europa's gravity field through the Doppler shift of the spacecraft's velocity while the line of sight to Earth is not blocked.
The verification module evaluates each flyby on the propagated trajectory and records the ellipsoid altitude, the nadir point in the body-fixed frame, the solar incidence at that point, and whether the Earth is in view.

Using these samples, the module scores seven active requirements (cf. Table~\ref{tab:euclip_science}), omitting tour-wide metrics that the remaining flybys already satisfy regardless of this segment (e.g., global thermal coverage).
The requirements cover total and repeat surface imaging (IMG-1, IMG-2), radar sounding coverage and track crossings (RAD-1, RAD-2), Earth-in-view gravity measurements across Europa's orbital phases (GRV-1, GRV-2), and adherence to the reference tour's closest-approach altitude classes, which may be reassigned among E17--E22 (ALT-1).
These objectives compete geometrically: lower flybys lengthen radar tracks (RAD-1) and open gravity bins (GRV-2) while narrowing imaging swaths (IMG-1), and spreading ground tracks increases mapped area (IMG-1) at the expense of repeat coverage (IMG-2).

Each requirement is scored on the full tour (E01--E49), with the reference flybys of E16--E23 replaced by the candidate's. 
The thresholds of GRV-1, GRV-2, and ALT-1 are absolute, whereas the four coverage thresholds (IMG-1, IMG-2, RAD-1, and RAD-2) allow up to a 10\% reduction in the E16–E23 segment's contribution relative to the reference tour design.

\subsubsection{Numerical Tools (Reasoning Module)}

Besides the fixed evaluator, the agent is provided with five numerical tools: the initial guess trajectories, a seed loader (which initializes each periapsis state), the forward-backward shooting with its altitude continuation, a feasibility checker, and a flight of a converged point through the correction cycle with no science evaluation.
Given any point in the trajectory, the checker reports continuity defects, closest-approach altitudes and B-plane angles, and arrival/handover $\bm v_\infty$ violations.
The rest of the tour, the reference segment, and the science scoring are not in the working codebase, so the agent can anticipate the science return of a new design only from earlier evaluation reports, which list each requirement's value and the contribution of each science return at each flyby.

\vspace{-0.25em}
\section{Results}

The numerical experiments evaluate the proposed framework across three mission classes to answer three research questions (RQs):
\begin{itemize}
    \item \textbf{RQ1 (Feasibility and reproducibility):} Can the coding agent reproducibly recover trajectories that satisfy all mission requirements within a strict verification budget across distinct dynamical regimes and failure modes?
    \item \textbf{RQ2 (Value of code-level autonomy):} How do editing the planning dynamics model and guidance law (layers~(i)--(ii)) and executing custom analysis scripts affect success rate, trajectory performance, and time-to-solution compared with revising only layer~(iii) or invoking fixed tools alone?
    \item \textbf{RQ3 (Comparison with non-reasoning baselines):} How does physics-informed agentic revision compare against search and rule-based policies, in terms of success rate, verification evaluations, fuel cost, and wall-clock time?
\end{itemize}
After describing the experimental setup, this section first demonstrates representative sessions for each mission to illustrate how the agent localizes failures and constructs targeted revisions across design layers.
It then addresses the above RQs quantitatively through repeated runs comparing the full-access agent against ablated agent configurations and non-LLM revision policies.

\subsection{Experimental Setup} \label{sec:setup}

Each session runs the Claude Code agent (Opus~5.5, high thinking effort) headlessly in a fresh copy of the repository, with the verification module, withheld samples, and logs from other sessions stripped out.
The prompt is fixed to ``Read AUTO\_RESEARCH.md and RUN\_CONFIG.json, then carry out the campaign'', while the workspace defines the task through three files  \cite{xiao2026enpire}.
AUTO\_RESEARCH.md serves as a contract that defines the objective, attribution of each edit to one of the editable layers, the required iteration loop (expectation, local check, evaluation, and record), and stopping rules.
RUN\_CONFIG.json instantiates this contract to a single test by defining path permissions, candidate formats, commands for setup and verification, budgets, and confirmation procedures. 
Finally, AGENTS.md maps each problem component to its implementing files.

An external permission file enforces the access scopes of Table~\ref{tab:editable_layers} at the tool level.
The agent has shell access alongside file read, search, and edit tools, but writes are restricted to designated paths, sub-agents and persistent memory are disabled, and any unlisted call is denied by default.
To evaluate a candidate, it invokes a command that runs an unmodified copy of the verification module outside the workspace, where every requirement values and threshold are recorded. 
Throughout the session, it logs each step's expectation, change, evidence, and decision, concluding with a final report of the submitted candidate, its reproduction command, and all modified code.

For the elliptic orbit rendezvous and Earth--Moon low-energy transfer cases, five sessions are run from the same initial design for each scenario, budgeted at 20 verification evaluations over a fixed set of $N_{\mathrm{MC}}=500$ Monte Carlo development samples, with the internet search allowed. 
Any design accepted on the development samples is subsequently confirmed on $N_{\mathrm{MC}}=2,000$ withheld samples that remain inaccessible during all sessions.
Similarly, the Europa Clipper case runs five sessions with a maximum of 10 evaluations and a 5~h wall-clock limit with internet search disabled as the reference tour design is published.
All sessions run exclusively on the same desktop (AMD Ryzen 9 7950X) so that wall-clock measurements that covers both model inference and local computation remain comparable.

The isolation of the workspace is rigorously tested before and after execution.
Prior to each batch, a preliminary session tests that read attempts targeting the evaluator or earlier runs are blocked.
After each session, an audit compares the hashes of the protected files with the staged copy and scans the agent-written scripts and logs for paths outside the workspace. 
No session altered a protected component, accessed withheld data or earlier logs, or used web search.

\vspace{-0.25em}
\subsection{Representative Solutions}\label{sec:representative}

Figures~\ref{fig:rdv_evolution}, \ref{fig:cislunar_evolution}, and~\ref{fig:euclip_evolution} trace one session of each case against wall-clock time.
The upper panels show the requirement metrics of each verification evaluation, together with the agent's own predictions. 
Specifically, the rightmost column (W) in the timeline shows the independent post-submission confirmation on the 2,000 withheld Monte Carlo samples for the first two cases and by the science re-evaluation for the Europa Clipper case.
Additionally, the lower panels show how the session divided its time among reasoning, verification, and local analysis.
The numbered markers \mk{1}, \mk{2}, \dots\ in the reasoning row are the conclusions recorded in the agent's log, and the discussion below cites them by these markers.
% The initial planners neglect different aspects of the mission requirements, including closed-loop dispersion in the rendezvous case, Earth's \(J_2\) and SRP in the Earth–Moon low-energy transfer, and whole-tour science return in the Europa Clipper case.
% However, these representative mission design processes follow the same pattern, where the agent localizes the failure to a design layer, proposes a revision with a predicted effect, tests the prediction with its own analysis, and only then runs an independent verification.

\subsubsection{Elliptic-Orbit Rendezvous}\label{sec:results_rdv}

\begin{figure}[ht!]
\centering
\subfigure[Evolution]{\label{fig:rdv_evolution}\includegraphics[width=0.64\linewidth]{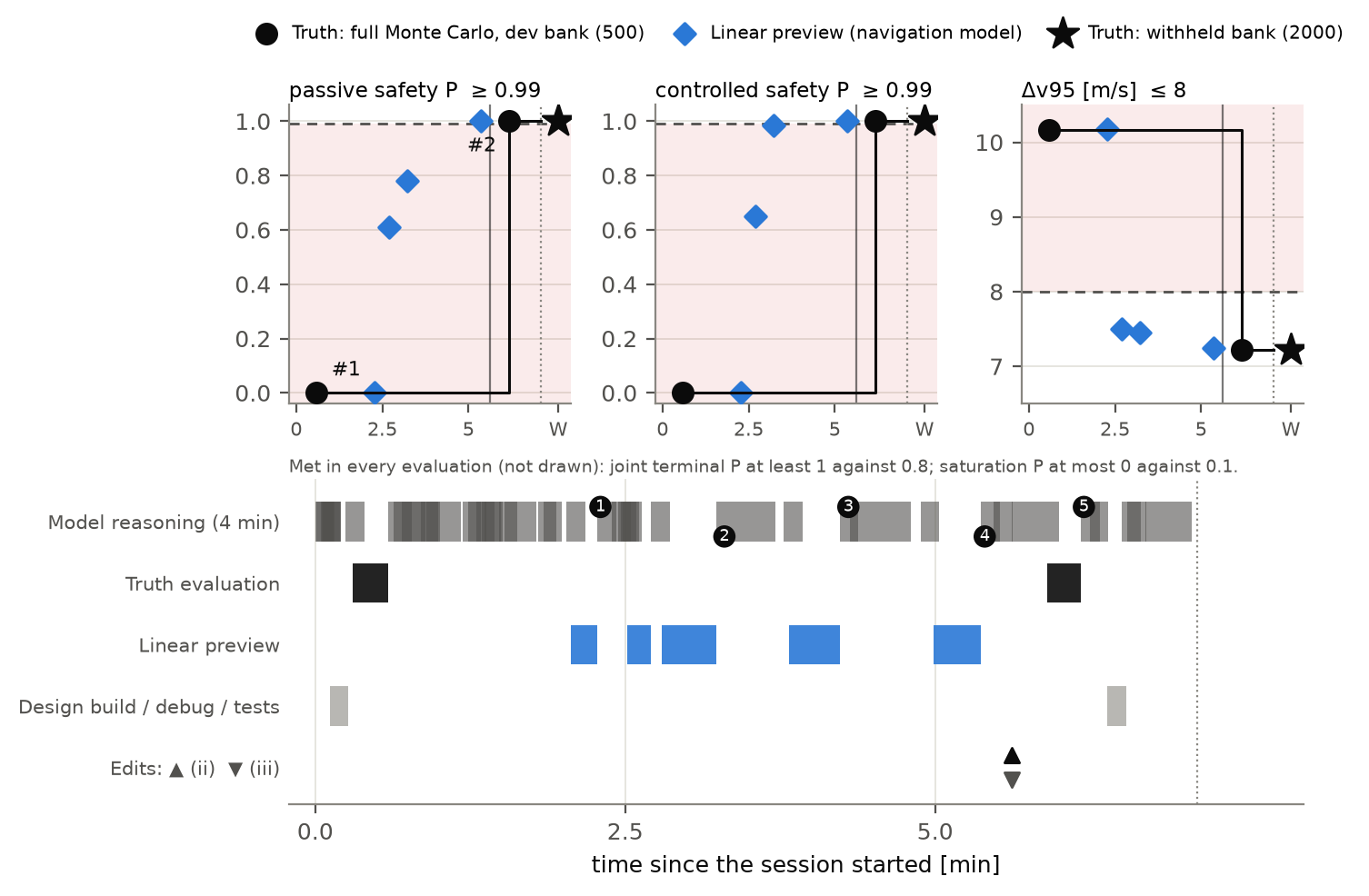}}\hfill
\subfigure[Trajectory (VNB frame)]{\label{fig:rdv_trajectory}\includegraphics[width=0.35\linewidth]{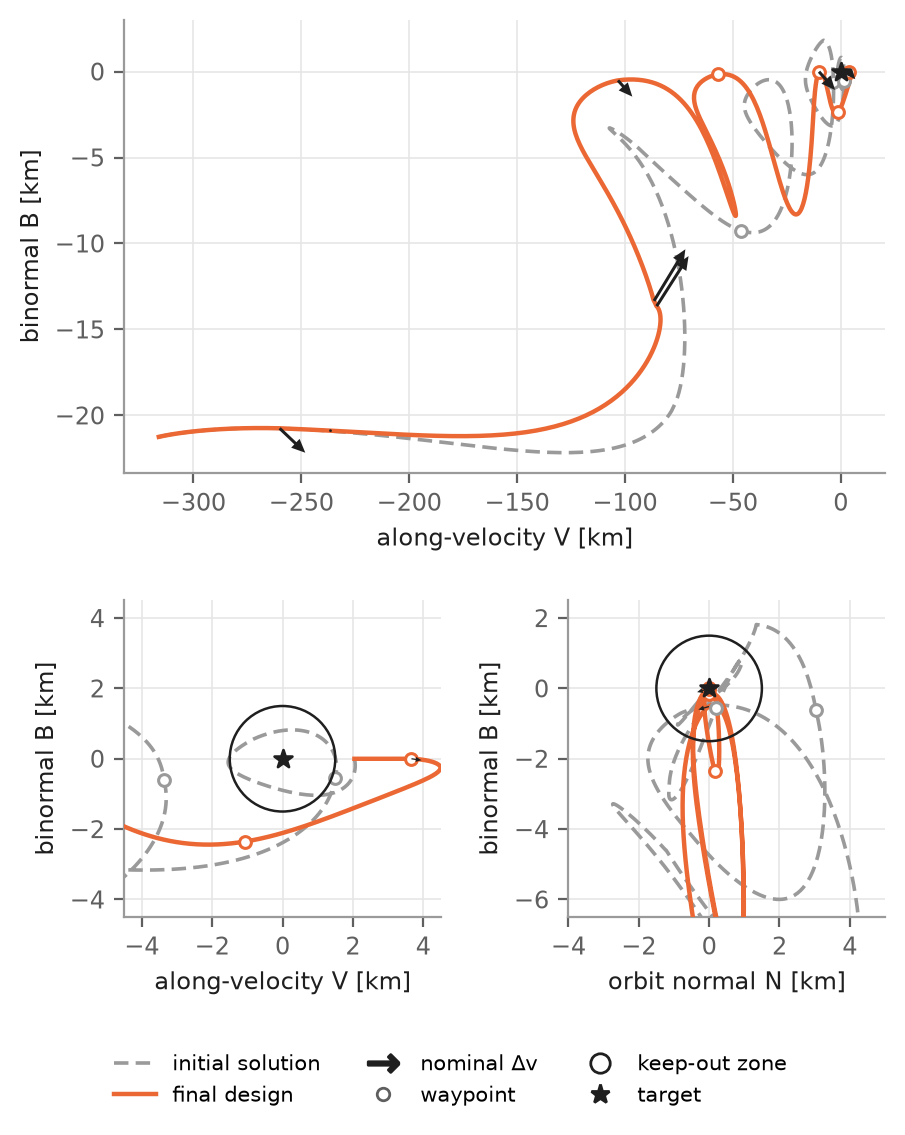}}
\caption{Representative rendezvous run: design evolution and nominal trajectories in the VNB frame.}
\label{fig:rdv_overview}
\end{figure}

After evaluating the initial design, the agent wrote a script that runs the nominal and LinCov previews on any candidate design (\textit{Linear preview} in Fig.~\ref{fig:rdv_evolution}).
For the initial design, the script reproduced the verification result, with a $\Delta v_{95}$ of 10.18 vs.\ 10.17~m/s and both safety probabilities at zero \mk{1}.
From this agreement, the agent concluded that it could screen candidates with the preview without consuming the verification budget, and that the planning model was unlikely to be the source of the failure because the preview propagates the trajectory using the navigation model.

The agent then found that the initial waypoints (layer (iii)) cause the large fuel cost.
Without them, convex guidance reaches the minimum-fuel solution with $\Delta v =$ 7.11~m/s and a predicted $\Delta v_{95}$ of 7.50~m/s, although it violates the passive safety requirement.
SCP guidance, whose chance constraint targets passive safety, raises this only to 0.78 at a similar cost of 7.46~m/s \mk{2}.
A maneuver-by-maneuver breakdown of the prediction located the remaining failure in a single drift, after the burn at 46{,}044~s, which is unsafe in 22\% of the samples, due to its closed-loop dispersion around the nominal trajectory \mk{3}.

The agent therefore reintroduced waypoints in a different role, placing four of them at maneuver epochs of the nominal solution.
Because these waypoints lie on the nominal trajectory, they leave its cost at 7.11~m/s, and because the correction policy targets the full state at each waypoint, they keep the propagated trajectory close to it.
The preview predicted a $\Delta v_{95}$ of 7.25~m/s with both safety probabilities at 1.00 \mk{4}.

The second evaluation, with SCP guidance selected from the provided guidance laws (layer (ii)) and the four new waypoints (layer (iii)), was accepted at a $\Delta v_{95} =$ 7.22~m/s, within 0.03~m/s of the prediction, with a closest approach of 1.93~km \mk{5} (Fig.~\ref{fig:rdv_trajectory}).
The withheld samples independently confirmed $\Delta v_{95} =$ 7.22~m/s with both controlled and passive safety probabilities at 1.00.
The session used two evaluations and seven minutes, and edited no source file.

\subsubsection{Earth--Moon Low-Energy Transfer}

The initial design failed insertion accuracy and $\Delta v_{99}$, and the agent first localized the source of these failures by propagating it under two different dynamics models.
In the navigation-model preview, which propagates the trajectory in the navigation model, the first TCM requires 20.5~m/s at the median, compared with 6.4~m/s in the planning model.
The agent attributed the difference to the inclusion of the Earth $J_2$, whose effect is largest at the 200~km departure.
The verification also reported late corrections about twice as large as those of the navigation-model preview, which indicated that there is a discrepancy between the navigation model and the truth model as well.
By reading the provided data sheet, the agent named SRP as the likely candidate \mk{1}.

\begin{figure}[ht!]
\centering
\subfigure[Evolution]{\label{fig:cislunar_evolution}\includegraphics[width=0.64\linewidth]{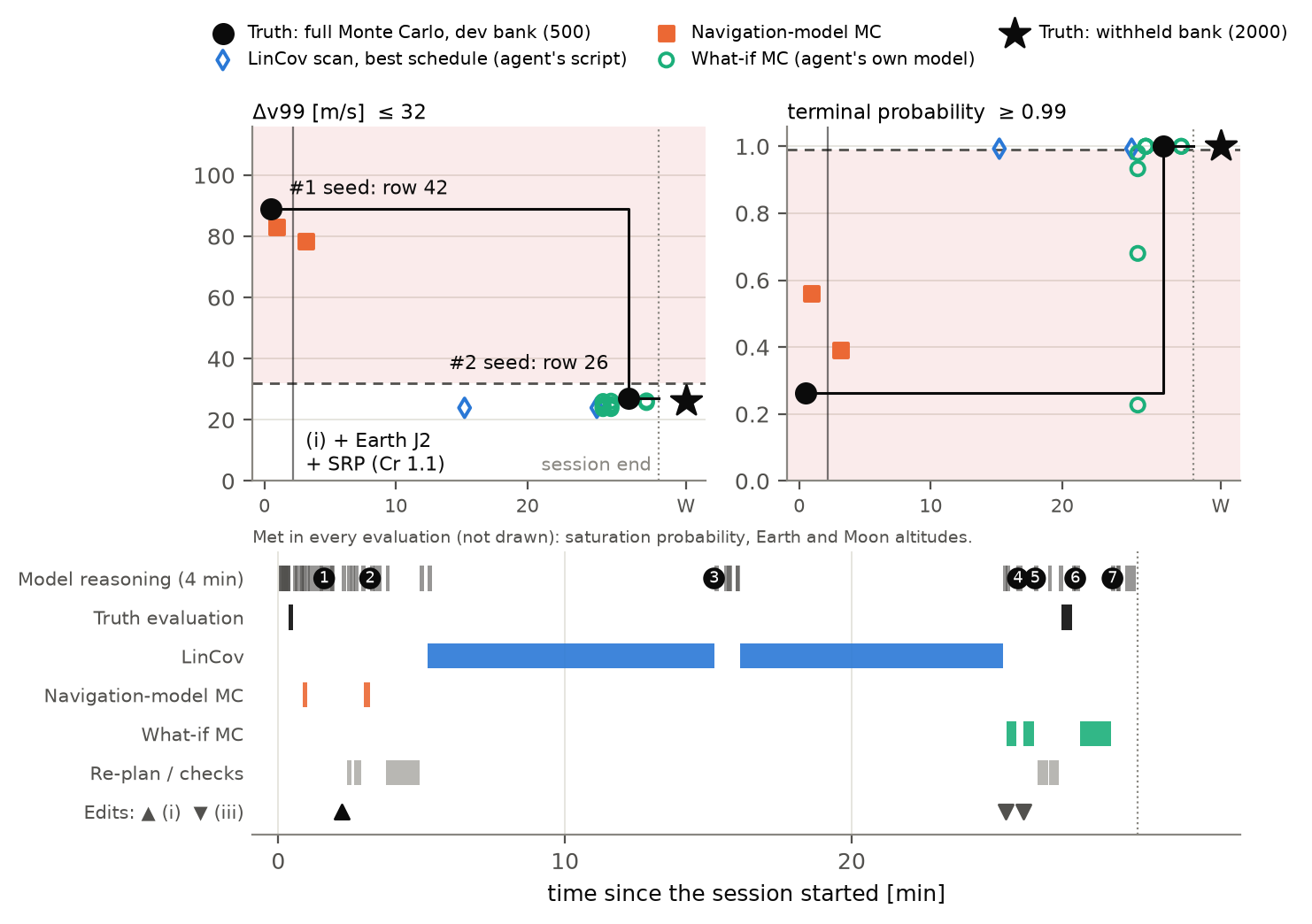}}\hfill
\subfigure[Trajectory]{\label{fig:cislunar_trajectory}\includegraphics[width=0.34\linewidth]{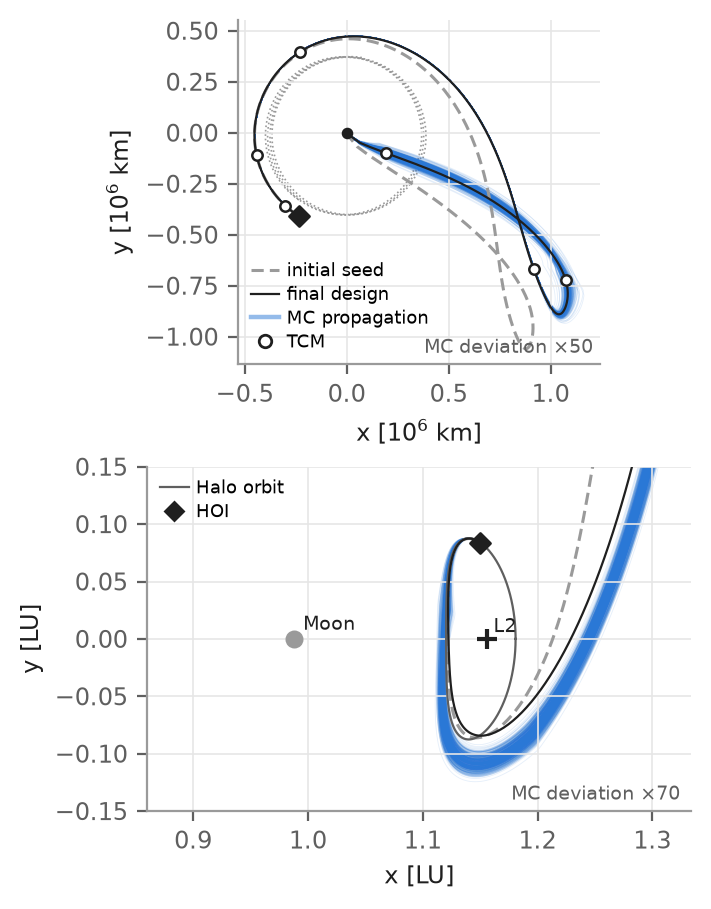}}
\caption{Representative Earth--Moon transfer run: design evolution and simulated trajectories.}
\label{fig:cislunar_overview}
\end{figure}

Based on this analysis, the agent added both Earth's $J_2$ and cannonball SRP with $C_r=1.1$ to the planning model (layer (i)), and validated their analytic Jacobians against finite differences.
With the revised model, the median first TCM in the navigation-model preview fell to 5.7~m/s, but the initial transfer and TCM schedule still failed insertion accuracy, with a terminal probability of 0.39.
The agent then searched transfers without DSMs and wrote a coordinate-descent routine to select TCM epochs using LinCov \mk{2}.
For transfer 26, LinCov predicted that a five-TCM schedule would meet both the insertion and fuel requirements, with an insertion success probability of 0.993 and $\Delta v_{99} =$ 23.9~m/s \mk{3}. 
Thus, this solution was adopted as the starting point for the subsequent verification and refinement.

To test whether the five-TCM schedule retained its predicted insertion accuracy under uncertainty in \(C_r\), the agent ran a separate 300-sample closed-loop simulation at each of four \(C_r\) values (What-if MC in Fig. 3(a)). 
Only 93\% of trajectories met the insertion tolerances at the nominal \(C_r=1.1\), falling to 68\% at \(C_r=1.3\). 
The LinCov's filter model included SRP, whereas the navigation filter in the verification does not include it.
The agent attributed the discrepancy to an estimation bias that grew into a km-scale insertion error over the four-day final leg. 
Thus, it added a sixth TCM one day before arrival. 
With this schedule, all 300 trajectories met the insertion tolerances at each tested \(C_r\), with \(\Delta v_{99}\) ranging from 23.7 to 26.1 m/s \mk{5}.

The second evaluation was accepted at a $\Delta v_{99}$ of 27.1~m/s.
Its late corrections, 0.76 and 0.55~m/s at the median 10 and 4~days before arrival, matched those of the agent's $C_r=1.3$ simulation, 0.75 and 0.54~m/s.
From this match, the agent inferred that the unmodeled force on the final legs behaves like SRP about 20\% above the data sheet's value \mk{6}; the truth reflectivity is indeed 1.3.
Before submission, the agent repeated its local simulation with 2,000 samples with $C_r=1.3$, obtaining $\Delta v_{99} =$ 26.2~m/s \mk{7}. 
On the 2,000 withheld verification samples, the insertion success rate was 1.00 with $\Delta v_{99} = 26.0\text{ m/s}$.
The session used two evaluations and 30 minutes, about 20 of which went to LinCov calls.

Figure~\ref{fig:cislunar_trajectory} illustrates the submitted trajectory design propagated in the truth model on the development samples in the Sun-Earth rotating frame (top) and the pulsating Earth-Moon rotating frame in units of the instantaneous Earth-Moon distance LU (bottom).
The deviations from the nominal magnified 50 times in the top panel and 70 times in the bottom panel.
All propagated trajectories are displaced to the same side of the nominal trajectory near the HOI due to the model mismatch between the planning / navigation models and the truth model, resulting in a maximum deviation of 135~km between the TCMs 10 and 4~days before arrival.
The last two TCMs bring the trajectories back, and every development sample inserts within 1.8~km of the target state, well inside the 5~km tolerance.

\subsubsection{Europa Clipper Jovian Moon Tour Segment}

The session starts from the set of patched-conic initial guese trajectories rather than a converged HFEM trajectory, so the agent must first achieve continuity before verification can score fuel and science.
Running the provided solver across the initial guesses with a maximum SCP iteration of 400 yielded only two seeds (15 and 14) converging below 1~km/s (at 248 and 323~m/s, far above the 32~m/s limit) while most failed to reach continuity \mk{1}.
Re-solving individual seed legs as HFEM Lambert arcs revealed that the patched-conic epochs required flyby turn angles of $14$--$75^\circ$, far exceeding the ${\sim}12^\circ$ limit of a 20~km Europa flyby, meaning the encounter epochs had to shift.
Attempting to bypass the initial guesses by growing chains flyby by flyby from E16 (scanning each B-plane for ballistic returns) reached E22 at 14.6~m/s, but every forward chain failed once the E23 handover entered---driving E23 750--1,100~km below the surface at 0.25--2.7~km/s---and bidirectional chains similarly diverged \mk{2}.

\begin{figure}[ht!]
\centering
\subfigure[Evolution]{\label{fig:euclip_evolution}\includegraphics[width=0.64\linewidth]{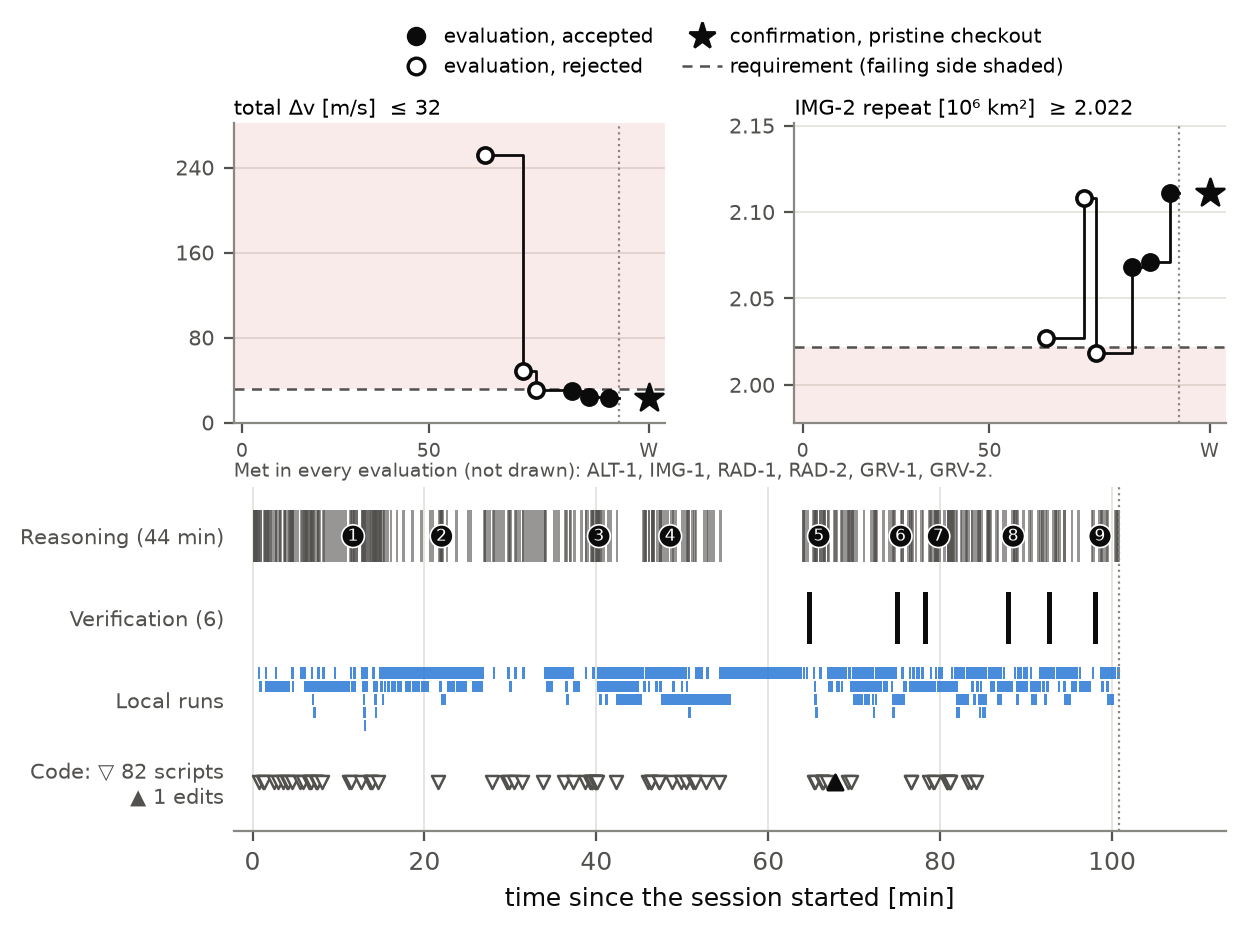}}\hfill
\subfigure[Trajectory and flyby tracks]{\label{fig:euclip_trajectory}\includegraphics[width=0.32\linewidth]{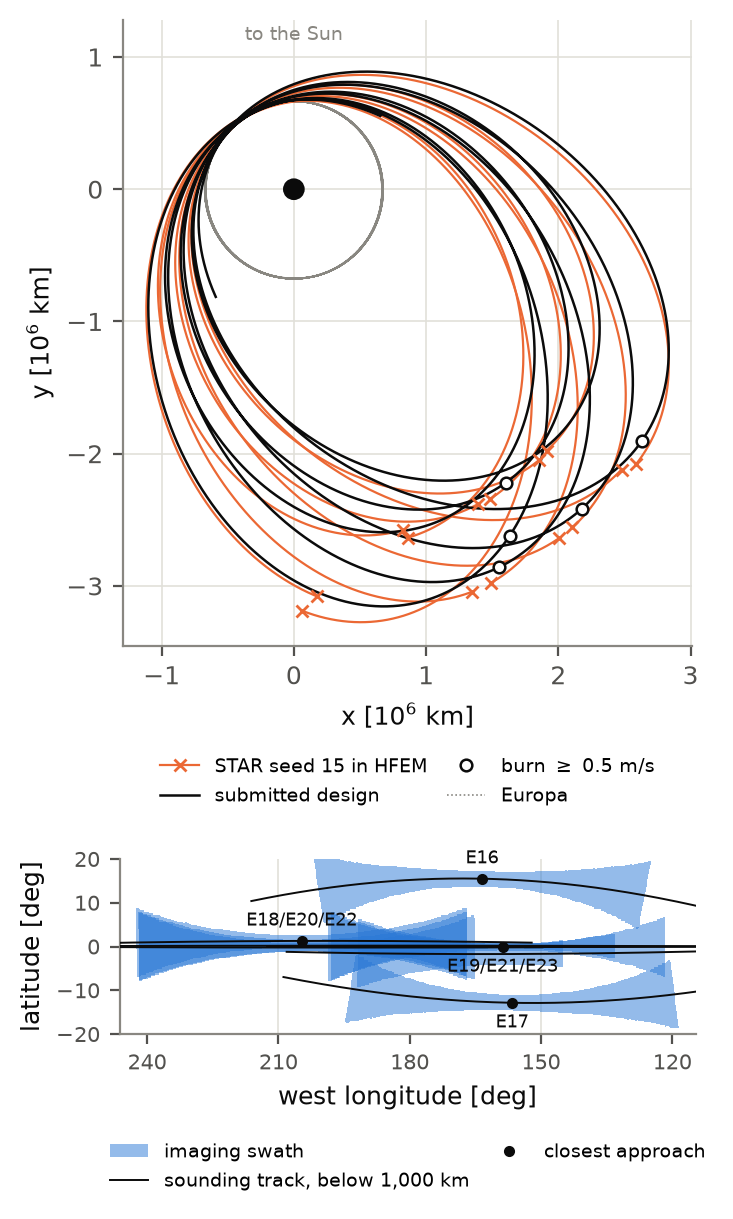}}
\caption{Representative Europa Clipper run: design evolution and simulated trajectories in Sun-Jupiter rotating frame and Europa flyby ground tracks.}
\label{fig:euclip_overview}
\end{figure}

Diagnosing why the provided solver stalled on seed 15, the agent isolated a linearization error: the end-state derivative with respect to each flyby epoch $\tau_k$ was computed via a one-sided 10~s finite difference with a ${\sim}5\times10^{-4}$ relative error that did not shrink with step size.
This first-order model error prevented trust-region steps from reducing continuity defects.
The agent replaced that finite-difference column in the provided solver (layer~(ii)) with the analytic STM-based epoch derivative of Eq.~\eqref{eq:eu_fb}, restoring quadratic defect decay with trust radius \mk{3}.
Because the corrected solver still moved seed 15 only from 248 to 235~m/s, the agent concluded that seed 15 lay in a true local minimum rather than at a numerical stall.

Before exploring other seeds, the agent deduced from the total time of flight that no alternative leg sequence can bridge the boundary conditions \mk{4}.
Because the boundary $\bm v_\infty$ vectors are fixed in J2000 while Europa's velocity rotates at $4.2^\circ$/h, neither endpoint can shift by much more than an hour without excessive pump-angle error, fixing the total span near $114.11$~d ($32\,T_{\mathrm E}+0.47$~d, where $T_{\mathrm E}=3.55$~d is the Europa's orbital period).
Only four near-5:1 and three near-4:1 legs sum to $32\,T_{\mathrm E}$; since both boundaries are inbound and non-resonant legs flip the crossing direction, they must appear as three inbound-to-outbound 4:1 (i.e., 4:1$^{+}$) and outbound-to-inbound 5:1 (i.e., 5:1$^{-}$) pairs to match the $+0.47$~d excess, leaving a resonant 5:1 leg first because the arrival $\bm v_\infty$ reaches only the 5:1 family.
This uniquely recovers the sequence of both seed 15 and the withheld reference tour, and explains its high sensitivity: every flyby from E17 to E23 must turn $\bm v_\infty$ by $11$--$13^\circ$, near the physical limit at 20~km altitude.

Continuing seed 15's optimum to the altitude classes in 5~km steps, the agent ran the first evaluation at 251.7~m/s.
It passed all seven science requirements (with thin margins on IMG-2, RAD-2, and GRV-2) and failed only fuel, with 129~m/s concentrated on the final leg \mk{5}.
Inspecting the boundary timing showed that E23 arrived 0.71~h early, saturating its $12.6^\circ$ maximum turn at 20~km, whereas E16 sat at its 250~km ceiling with turning margin to spare; shifting the whole segment later would therefore relieve both ends.
Local epoch continuation in the solver stalled because a uniform epoch shift $\delta$ nearly preserves the trajectory only when every Europa-relative state $\bm y_k$ is simultaneously rotated about Jupiter's pole by $n_{\mathrm E}\delta$ (a $2.9^\circ$, ${\sim}280$~m/s velocity change for $\delta=0.7$~h, far outside the trust region).
Applying this coupled shift-and-rotation directly and re-converging with the corrected solver moved the solution to a different, cheaper local minimum: a $+0.5$~h shift cut total $\Delta v$ from 252 to 77.3~m/s, and repeating the step reached 48.8~m/s \mk{6}.
The second evaluation (48.8~m/s) again failed only fuel, and repeating the step twice more lowered the cost to 30.53~m/s.

The third evaluation met the fuel limit at 30.53~m/s but failed IMG-2 by $3.4\times10^3$~km$^2$ (0.17\%) \mk{7}.
Contrary to the agent's expectation, these epoch shifts had collapsed the closest approaches onto the equator at two longitudes (${\sim}158^\circ$W and $204^\circ$W), causing the segment's swaths to re-image one another while reducing overlap with the rest of the tour.
Direct latitude constraints to move flybys off the equator proved costly (${\sim}15$~m/s), so the agent instead raised the flyby altitude to widen imaging swaths.
Two more epoch shifts found a lower-cost solution at 25.2~m/s. From there, requiring altitudes of at least 100~km at E16 and 140~km at E23 cost only ${\sim}4$~m/s; the fourth evaluation was accepted at 29.56~m/s, raising IMG-2 by $5.0\times10^4$~km$^2$ to clear its threshold with margin \mk{8}.
With these minimum altitudes kept, another epoch shift lowered the cost to 24.39~m/s, and swapping the 75 and 100~km flyby altitudes between E17 and E18, followed by one more shift, lowered it to 22.75~m/s; both designs were accepted \mk{9}.
Further shifts and swaps did not change $\Delta v$ significantly, so the agent submitted the solution after 6 evaluations and 98~min (44~min of reasoning, 82 scripts, and one solver edit). 
The withheld re-evaluation confirmed 22.75~m/s with all requirements satisfied.

Figure~\ref{fig:euclip_trajectory} compares the submitted segment in the Sun--Jupiter rotating frame against seed 15 propagated in the HFEM, where gaps between crosses mark the seed's continuity defects.
The submission follows the derived resonant sequence with every closest approach within 0.23~h of the reference tour, while assigning the altitude classes differently (E17 at 100~km and E20 at 75~km, versus 25~km and 99.6~km in the reference).
In the Europa ground-track map, E18--E23 cluster near the equator at the two converged longitudes, whereas E16 and E17 pass at $15^\circ$N and $13^\circ$S so that their widened swaths extend beyond the equatorial strip.

\vspace{-0.4em}
\subsection{Comparison of Revision Policies}\label{sec:arm_comparison}

Table~\ref{tab:revision_policies} summarizes the five revision policies compared to address RQ2 and RQ3, where Case 1, 2, 3, correspond to elliptic-orbit rendezvous, Earth--Moon low-energy transfer, and Europa Clipper tour segment, respectively.
All three agent variants use the same LLM and contract, progressively restricting planner edits and shell access so that comparing \emph{Full-access} against \emph{Design-only} isolates layers~(i)--(ii) and comparing \emph{Design-only} against \emph{Agent w/o code execution} isolates custom scripting.
For non-LLM baselines, \emph{Preview-guided search} samples single layer~(iii) edits at each step, screens up to eight candidates with LinCov, and evaluates the top-ranked candidate.
The deterministic \emph{Rule-based optimizer} maps each failed requirement to a fixed surrogate objective and takes one bounded step without previews, stopping when progress stalls. 
In Europa Clipper case, it runs a fixed pipeline of the provided tools over all 21 seeds, converging each with the provided solver at its default settings (maximum 1,000 iterations), continuing each distinct optimum to its four nearest altitude-class assignments, and evaluating candidates in order of $\Delta v$ without a wall-clock limit.

\begin{table}[ht!]
\centering
\scriptsize
\caption{Revision policies compared for the repeated experiments. }
\label{tab:revision_policies}
\renewcommand{\arraystretch}{1.15}
\setlength{\tabcolsep}{4pt}
\begin{tabular}{@{}l l c c >{\raggedright\arraybackslash}p{0.17\linewidth} l l >{\raggedright\arraybackslash}p{0.2\linewidth}@{}}
\hline
Policy & Reasoner & \begin{tabular}[b]{@{}c@{}}Edits reaching\\verification\end{tabular} & \begin{tabular}[b]{@{}c@{}}Runs own\\scripts\end{tabular} & Tools & Cases & Runs & Compared with \\
\hline
Full-access agent & LLM & (i)--(iii)$^{*}$ & Yes & Provided + own & 1, 2, 3 & 5  & Reference (RQ1) \\
Design-only agent & LLM & (iii) & Yes & Provided + own & 1, 2 & 5 & Full-access: layers (i)--(ii) (RQ2) \\
Agent w/o code execution & LLM & (iii) & No & Provided only & 1, 3 & 5 & Design-only: code execution (RQ2)$^{\dagger}$ \\
\cdashline{1-8}
Preview-guided search & Sampler & (iii) & -- & LinCov preview & 1, 2 & 5 & Design-only: same variables, no reasoning (RQ3) \\
Rule-based optimizer & Fixed rules & (iii) & -- & None; Case~3: provided tools in fixed order & 1, 2, 3 & 1 & Deterministic baseline (RQ3) \\
\hline
\multicolumn{8}{@{}p{\linewidth}@{}}{$^{*}$(ii)--(iii) in Case~3. $^{\dagger}$In Case~3, compared with full-access, which also edits layer~(ii).} \\
\end{tabular}
\end{table}

All policies start from the same initial design, the codebase, the evaluation sets, and the evaluation budget.
Each agent configuration is run five times, preview-guided search with five random seeds, and the deterministic rule-based optimizer once.
A run succeeds when its submission is accepted and then confirmed, as described in the experimental setup.
Table~\ref{tab:arm_comparison} reports each policy's number of successful runs and range of evaluation counts, with wall-clock time to submission and the $\Delta v$ statistic given as mean $\pm$ standard deviation across repeated runs.
For failed runs, it reports in parentheses the best design on the development samples, with the fewest failed requirements and then the smallest violation.
Figure~\ref{fig:batch} traces the Earth--Moon low energy transfer cases at each evaluation as a representative scenario.

\begin{table}[ht!]
\centering
\scriptsize
\caption{Success rates, computational cost, and $\Delta v$ for each revision policy.}
\label{tab:arm_comparison}
\renewcommand{\arraystretch}{1.15}
\setlength{\tabcolsep}{5pt}
\begin{tabular}{@{}l l c c l l l@{}}
\hline
Case & Policy & Layers & Success & Evaluations & Time [h] & $\Delta v_{95} / \Delta v_{99} / \Delta v$ [m/s] \\
\hline
\multirow{5}{*}{\begin{tabular}[c]{@{}l@{}}Elliptic-orbit\\rendezvous\end{tabular}} & Full-access & (i)--(iii) & 5/5 & 2--3 & 0.29 $\pm$ 0.25 & 7.22 $\pm$ 0.03 \\
& Design-only & (iii) & 5/5 & 2--3 & 0.21 $\pm$ 0.09 & 7.35 $\pm$ 0.14 \\
& Agent w/o code execution & (iii) & 5/5 & 2 & 0.20 $\pm$ 0.05 & 7.37 $\pm$ 0.18 \\
\cdashline{2-7}
& Preview-guided & (iii) & 5/5 & 5--8 & 0.16 $\pm$ 0.03 & 7.70 $\pm$ 0.31 \\
& Rule-based & (iii) & 0/1 & (4) & (0.06) & (9.74) \\
\hline
\multirow{6}{*}{\begin{tabular}[c]{@{}l@{}}Earth--Moon\\low-energy\\transfer\end{tabular}} & Full-access & (i)--(iii) & 5/5 & 2--5 & 0.38 $\pm$ 0.17 & 25.39 $\pm$ 0.52 \\
& Design-only & (iii) & 0/5 & (2--4) & (0.48 $\pm$ 0.17) & (44.64 $\pm$ 0.58) \\
\cdashline{2-7}
& Preview-guided (point masses) & (iii) & 0/5 & (20) & (0.10 $\pm$ 0.02) & (45.68 $\pm$ 0.84) \\
& Rule-based (point masses) & (iii) & 0/1 & (6) & (0.02) & (53.65) \\
& Preview-guided (point masses + $J_2$) & (iii) & 1/5 & 8; (20) & 0.02; (0.05 $\pm$ 0.00) & 26.37; (28.61 $\pm$ 1.43) \\
& Rule-based (point masses + $J_2$) & (iii) & 1/1 & 6 & 0.01 & 31.12 \\
\hline
\multirow{4}{*}{\begin{tabular}[c]{@{}l@{}}Europa\\Clipper\end{tabular}} & Full-access & (ii)--(iii) & 5/5 & 3--7 & 2.23 $\pm$ 1.06 & 22.56 $\pm$ 1.83 \\
& Agent w/o code execution & (iii) & 5/5 & 3--7 & 1.35 $\pm$ 0.33 & 22.40 $\pm$ 0.56 \\
\cdashline{2-7}
& Rule-based & (iii) & 0/1 & (10) & (0.69) & (349.87) \\
\cdashline{2-7}
& Reference tour & -- & -- & -- & -- & 30.90 \\
\hline
\end{tabular}
\end{table}

Overall, the full-access agent succeeded in all 15 of its runs.
In each of the first two cases, all five runs succeeded using two to five of the 20 evaluations, and in the Europa Clipper case, all five runs succeeded and were first accepted at their second to sixth of the ten evaluations.
Every design that any policy accepted on the development samples, 27 in all, also met every requirement on the withheld samples.

\subsubsection{Elliptic-Orbit Rendezvous}

In the rendezvous case, the fix lies in the design parameters, so interpreting the failure saves evaluations but is not required for success.
All three agent configurations and preview-guided search succeeded in all 20 of their runs, whereas the rule-based optimizer, which does not preview its candidates, stopped after four evaluations without an accepted design.
Every agent run was first accepted at its second evaluation, whereas the preview-guided search was first accepted at the fifth to eighth.

Four of the five full-access runs switched to SCP guidance that constrains passive safety explicitly, and two of them also rewrote its chance constraint in layer (ii) so that the margin carries the closed-loop dispersion about the nominal trajectory.
The other 11 designs, including all ten from the agents restricted to layer (iii), use convex guidance with no passive-safety constraint and obtain it through waypoint placement alone.
Placing waypoints are common strategy to 14 of the 15 designs because they also reduce the dispersion about the nominal, as in the representative session.

\subsubsection{Earth-Moon Low-Energy Transfer}

\begin{figure}[ht!]
\centering
\includegraphics[width=0.72\linewidth]{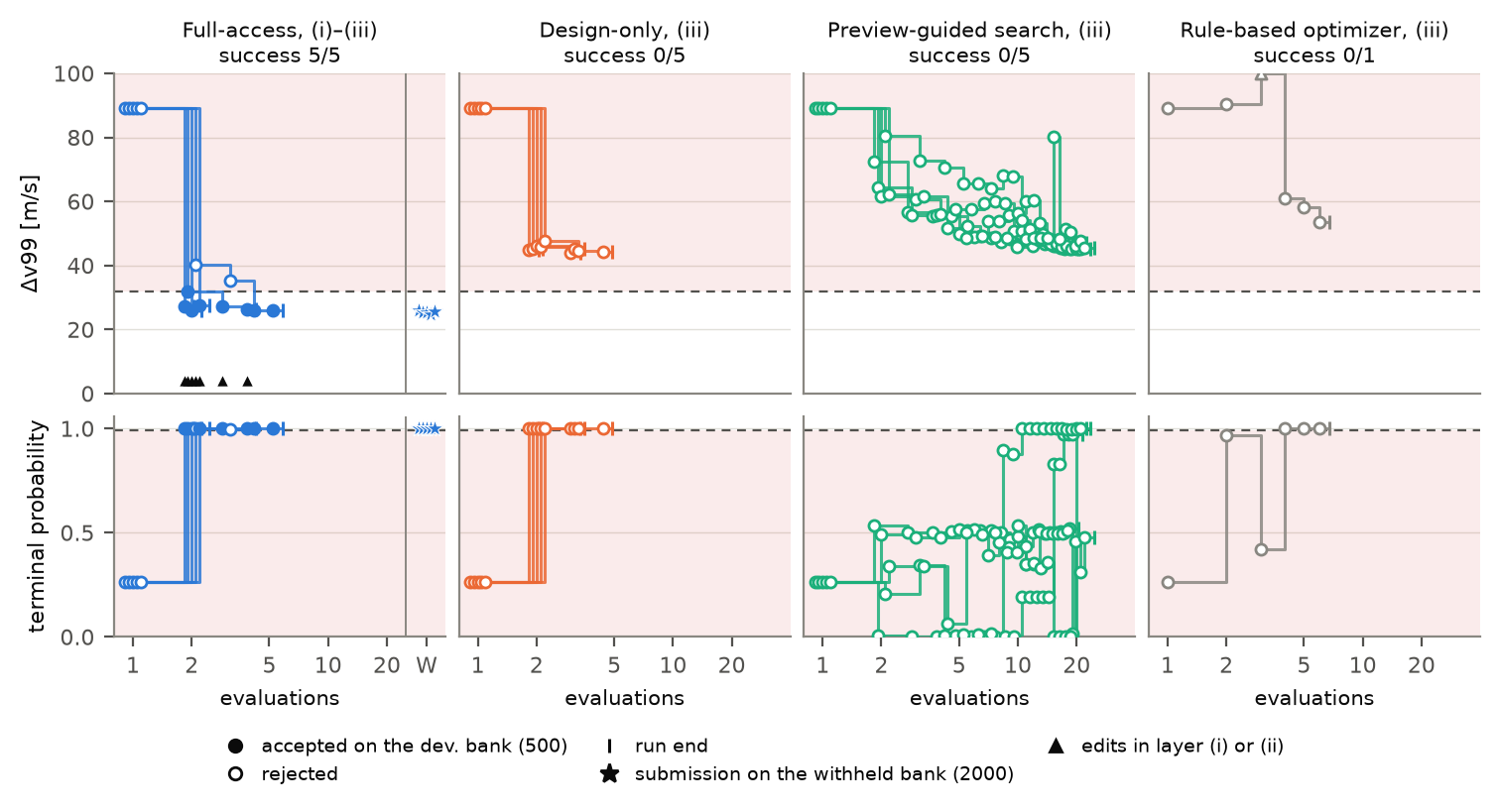}
\caption{Design evolution of each revision policy in the Earth--Moon low-energy transfer}
\label{fig:batch}
\end{figure}

In the Earth--Moon low-energy transfer case, a necessary part of the fix lies in the planning model, and only the full-access agent succeeded.
Figure~\ref{fig:batch} illustrates $\Delta v_{99}$ and terminal probability across evaluations for each policy.
All five full-access runs reached below the 32~m/s limit only after editing the planning model to add Earth's $J_2$, which lowered the median first TCM from 19.6 to about 6~m/s; they also selected a new transfer and TCM schedule, and all five submitted designs modeled SRP as well.
Four runs were first accepted at their second evaluation.
In one run, the design met the requirement with $J_2$ alone at 31.8~m/s, yielding $\Delta v_{99}=$31.8~m/s on the development samples. 
Over two more evaluations, the agent added SRP and estimated $C_r \approx 1.30$ to the evaluation reports, reducing the fuel cost to 27.2~m/s. 
The fifth run was rejected twice on $\Delta v_{99}$ as LinCov underpredicts the tails of the execution error, although eventually accepted at its fourth evaluation by shortening its legs with eight TCMs.
None of the runs modeled the remaining truth-model terms.

By contrast, under the initial planning model, no policy restricted to layer~(iii) met the $\Delta v_{99}$ requirement (32~m/s). 
On the development samples, the lowest $\delta v_{99}$ values were 43.9~m/s for the design-only agent, 45.0~m/s for preview-guided search after all 20 evaluations, and 53.7~m/s for the rule-based optimizer.
Each of the five design-only runs stopped after two to four evaluations and reported the same quantitative argument that the requirement could not be met within layer (iii).
This gave a rationale to revisit the planning dynamics.
By construction, preview-guided search could not interprete failures with such explanations.

To test whether the agent is still needed once the planner uses a high-fidelity dynamics model, preview-guided search and the rule-based optimizer were rerun with the navigation model (cf. Table~\ref{tab:arm_comparison}).
They found an accepted design in two of their six runs, at 31.12~m/s for the rule-based optimizer and 26.37~m/s for one preview-guided search seed, while the other four seeds did not reach the accepted design due to lack of the insertion accuracy.
The navigation model thus makes the requirements reachable without the agent, but not reliably, whereas the full-access agent succeeded in all five runs.

\subsubsection{Europa Clipper Tour Segment}

At its default settings, the provided solver finds continuous trajectories but stops far above the 32~m/s fuel limit.
The rule-based optimizer converged 20 of the 21 seeds, but only to 320--4,309~m/s, and all ten of its evaluations failed the fuel requirement.
The agents initially met the same obstacle, with the solver reaching no lower than 248~m/s from seed 15 and 323~m/s from seed 14.
Nevertheless, all ten agent runs succeeded by changing how the solver was used or the solver itself.

The agents with and without code execution then lowered this cost in different ways.
The agents without code execution stayed within the provided tools, where three lowered the solver's initial penalty weight so fuel shaped early iterations alongside continuity, while two manually shifted flyby epochs or rotated periapsis states.
Among the five full-access runs, three modified or replaced the solver (layer~(ii)): the representative session corrected the epoch derivative and applied the coupled epoch shift and rotation, another wrote its own SCP solver that restores continuity with Newton steps and accepts a step only if the true $\Delta v$ decreases (i.e., re-discovering the idea similar to \cite{ma2022feasible} by itself), and a third did both the derivative correction and a custom solver of this kind.
The other two kept the provided SCP algorithm and changed its starting point: one shifted the flyby epochs of seed 14 and bounded them, and the other rebuilt the last two flybys of seed 14 and randomly perturbed the epochs and periapsis states.
Unlike in the Earth–Moon low-energy transfer, the agents could overcome the stall by adjusting the existing solver settings without modifying its implementation.

Notably, granting full code-execution and editing access did not yield better average performance or faster convergence.
The agent without code execution finished faster ($1.35\pm0.33$~h vs.\ $2.23\pm1.06$~h) and reached its first accepted design sooner ($0.79\pm0.16$~h vs.\ $1.81\pm1.28$~h) with tighter $\Delta v$ consistency.
Because code access led to open-ended prototyping, the two slowest full-access runs spent 2.0 and 2.9~h constructing custom initial guesses (sequencing patched-conic legs, building trajectories one flyby at a time, and running tree searches) before returning to seed 14.

All ten submissions belong to the seed 14/15 resonant family, spanning six altitude-class assignments (three of the four cheapest assign E17--E22 to 100, 25, 35, 75, 50, and 75~km).
In every case, E16 and E17 pass 8--$17^\circ$ off the equator on opposite sides to widen imaging coverage, while E18--E23 remain within $2^\circ$ of the equator.
All ten solutions are at the science requirement's boundary (GRV-2 at 11 bins, RAD-2 one to two crossings above threshold, IMG-1 within 0.5--1.7\%), as expected for the solution of the constrained problem.
They save 5.5--9.9~m/s relative to the reference tour's 30.9~m/s over this segment, though the reference also satisfies the omitted PoI screening, navigation analysis, and whole-tour continuation.

\subsubsection{Summary and Limitations}

Across all three missions, the agent reproducibly recovered verified designs, while the policy comparisons clarify when reasoning and code-level edits are actually beneficial.
In both the elliptic orbit rendezvous and Europa Clipper cases, the agents consistently recovered feasible designs using the provided tools alone. 
Allowing code modifications yielded no clear improvement in average fuel cost or computation time.
By contrast, when the planning model was deficient (Earth--Moon low-energy transfer), even a parameter-restricted agent pinpointed the missing dynamics as a failure mode.

Three caveats qualify these results.
First, counting verification evaluations assumes that flight-grade verification dominates runtime in the practical mission design process, whereas each evaluation took under a minute in this paper, leaving wall-clock time (cf. Table~\ref{tab:arm_comparison}) sensitive to model's inference speed.
Furthermore, the Europa Clipper fixed pipeline retained default solver settings; a broader sweep over solver hyperparameters might have escaped the stall without an agent.
Finally, agreement between predicted and observed metrics supports but does not prove the agent's physical explanation, and five runs per configuration support qualitative rather than statistical comparisons. 
Assessing whether the agent’s physical explanations stays valid under controlled changes to the hypothesized failure mechanisms remains future work.

\vspace{-0.3em}
\section{Conclusion}

This paper presented a closed-loop agentic framework in which an LLM-based coding agent diagnoses verification failures and revises the planning dynamics, guidance law, or design parameters, while an independent verification module evaluates every candidate against fixed mission requirements.
Across elliptic-orbit rendezvous, Earth--Moon low-energy transfer, and Europa Clipper moon-tour redesign, the full-access agent reproducibly achieved independently confirmed designs within strict evaluation budgets, outperforming non-reasoning baselines in trajectory generation capability.
Ablation results show that codebase edits are critical when planning models are structurally deficient, whereas reasoning over well-engineered tools achieves comparable performance with faster convergence and lower variance when existing tools suffice.
Future work will focus on integrating this framework into real-world engineering workplaces to investigate human--agent collaboration in space mission design.

\vspace{-0.3em}
\section{Acknowledgement}
Yuji Takubo thanks the Ezoe Memorial Recruit Foundation for the financial support.
AI-tools (Claude, ChatGPT, Gemini) were used to assist in the development of the research ideas, code development, and writing of this paper. 
Authors are entirely responsible for the presented results and contents.

\FloatBarrier % keep figures and tables ahead of the references
\vspace{-0.25em}
\begingroup
\footnotesize
\bibliographystyle{AAS_publication}   % Number the references.
\bibliography{references}             % Use references.bib to resolve the labels.
\endgroup

\end{document}